\documentclass[preprint,comments,norevision]{ptephy_om}
\preprintnumber{RIKEN-iTHEMS-Report-26}
\revisionnum{1}

\usepackage{booktabs}

\usepackage{hyperref}
\usepackage{orcidlink}

\usepackage{placeins}

\newcommand{\sY}[2]{{}_{s}Y_{#1#2}} 
\newcommand{\kH}{\vsub{\tilde{k}}{H}} 
\newcommand{\calP}{\mathcal{P}} 
\newcommand{\calA}{\mathcal{A}} 
\newcommand{\jmax}{\vsub{j}{max}}
\newcommand{\jmin}{\vsub{j}{min}}

\title{Kerr quasinormal modes and excitation factors from complex scaling}

\author{Shoya Ogawa \orcidlink{0000-0003-0900-2486}}
\affil{Department of Physics, Kyushu University, 744 Motooka, Nishi-ku,
Fukuoka 819-0395, Japan
\email{ogawa.shoya.615@m.kyushu-u.ac.jp}
}

\author[2]{Takuya Hirose \orcidlink{0000-0003-0962-8884}}
\affil[2]{Faculty of Science and Engineering, Kyushu Sangyo University,
Fukuoka 813-8503, Japan
\email{t.hirose@ip.kyusan-u.ac.jp}
}

\author[3]{Okuto Morikawa \orcidlink{0000-0002-0044-4491}}
\affil[3]{Center for Interdisciplinary Theoretical and Mathematical Sciences (iTHEMS),
RIKEN, Wako 351-0198, Japan
\email{okuto.morikawa@riken.jp}
}

\begin{document}
\begin{abstract}
In this paper, by using the complex scaling method, we compute quasinormal
modes (QNMs) of Kerr black holes as eigenvalues of a finite-dimensional
matrix problem.
We expand the Teukolsky variable in spin-weighted spherical harmonics, which
do not depend on the frequency; then, the rotation couples neighboring angular
channels, and the radial problem becomes quadratic in the frequency.
After the complex scaling of the tortoise coordinate and the expansion in
shifted Gaussians, the QNM condition becomes a quadratic eigenvalue problem,
which we solve by linearization.
For gravitational perturbations, the frequencies agree with Leaver's method to
about $10^{-10}M^{-1}$ at moderate spins and to better than
$4\times10^{-8}M^{-1}$ up to $a/M=0.99$ for the fundamental $l=2$ and $3$
modes with $m=2$, and to $2\times10^{-10}$ in $2M\omega$ for $l=2$, $m=0$ and
$\pm1$ up to $a/M=0.9998$.
A single diagonalization yields modes with several multipole and overtone
numbers at once.
Since the separation of variables is not assumed, the method applies without
change to non-separable equations, as we demonstrate for a model perturbation
that depends on both the radial and the polar coordinates.
Then, we normalize the eigenvectors by the bilinear form of the complex-scaled
problem, which gives the residues of the Green function without
regularization.
By using them, we compute QNM excitation factors, which are consistent with
published data within relative differences of $10^{-8}$ to $10^{-6}$ for
well-exposed modes, and the first-order frequency shifts, which are consistent
with those of the model problem.
\end{abstract}
\maketitle

\tableofcontents

\section{Introduction}
\label{sec:intro}

Quasinormal modes (QNMs) of the Kerr black hole~\cite{Kerr:1963ud} are
determined by two conditions that are tied together: the Teukolsky
equation~\cite{Teukolsky:1972my,Teukolsky:1973ha} separates into a radial and
an angular ordinary differential equation, and the radial equation depends on
the complex frequency both explicitly and through the separation constant of
the angular equation.
QNMs are the characteristic damped oscillations of perturbed black
holes~\cite{Kokkotas:1999bd,Berti:2009kk,Konoplya:2011qq}; they govern the
ringdown stage of the gravitational-wave signal of a binary
merger~\cite{LIGOScientific:2016aoc} and are the basis of black-hole
spectroscopy~\cite{Dreyer:2003bv,Berti:2005ys,Berti:2025hly}.
For the Kerr black hole, the QNM frequencies depend only on the mass and the
angular momentum, and the frame dragging, the superradiance, and the more
involved separation of variables make the spectral problem different from the
Schwarzschild case.

Leaver's continued-fraction method~\cite{Leaver:1985ax} solves the two
conditions simultaneously; with later
refinements~\cite{Nollert:1993zz,Cook:2014cta,Stein:2019mop}, it has been the
reference for accuracy.
Another approach integrates the radial equation along a path in the complex
plane of the radial coordinate, on which the solution that grows
exponentially on the real axis becomes oscillatory or
decaying~\cite{Glampedakis:2003dn}.
Recently, the frequencies and the excitation factors of Kerr QNMs have been
obtained up to $a/M=1-10^{-6}$, with 40 digits for the frequencies and 16
digits for the excitation factors, and the data have been made publicly
available~\cite{Motohashi:2024fwt,Motohashi:2024zenodo}.\footnote{%
Here, $M$ and $a$ are the mass and the angular momentum per unit mass of the
Kerr black hole, respectively; we define them in Sect.~\ref{sec:review}.}
In Ref.~\cite{Motohashi:2024fwt}, the excitation factors were computed by two
independent methods, that is, by an improved version of the method of
Ref.~\cite{Zhang:2013ksa} and by a formula that expresses the excitation factor in terms of the norm of the QNM
defined by a biorthogonal product along a complex contour.
These results have been confirmed independently by using the generalized
Sasaki--Nakamura equation and a path in the complex tortoise coordinate with
separate rotation angles toward the horizon and toward infinity, which gives
the frequencies and the excitation factors up to the seventh overtone and up
to $a/M=0.9999$~\cite{Lo:2025njp}, and by using confluent Heun
functions~\cite{Kubota:2025hjk}; see Ref.~\cite{Kubota:2025hjk} also for a
comparison of the excitation factors in the literature, which depend on
conventions such as the additive constant of the tortoise coordinate.
In these methods, the modes are determined one at a time by a root search in
the complex frequency plane.
On the other hand, in hyperboloidal formulations, the QNM boundary conditions
become regularity conditions, and the QNMs are eigenvalues of a
non-self-adjoint
operator~\cite{Ansorg:2016ztf,PanossoMacedo:2019npm,Ripley:2022ypi,PanossoMacedo:2024nkw}.
More recently, Assaad and Panosso Macedo~\cite{Assaad:2025nbv} combined this
framework with a spectral discretization in both the radial and the polar
coordinates, without separating the angular dependence; then, for each
azimuthal number, a single eigenvalue problem yields modes with different
multipole and overtone numbers at once.
Matrix representations of the radial Teukolsky equation have also been
obtained in a polynomial basis that is adapted to the QNM boundary conditions
and tridiagonalizes the radial operator~\cite{London:2026npk}, together with a
radial scalar product for QNMs~\cite{London:2026rsp}.\footnote{%
For spectral methods that treat the perturbation equations as partial
differential equations for problems that do not separate or decouple, see
Refs.~\cite{Dias:2015wqa,Chung:2023zdq,Chung:2023wkd,Blazquez-Salcedo:2023hwg,Ghosh:2023etd}
and references therein; solvers based on physics-informed neural networks have
also been proposed~\cite{Pombo:2025urp,Ferrer-Sanchez:2026kqn}.}

The complex scaling method
(CSM)~\cite{Aguilar:1971ve,Balslev:1971vb,Simon1972BalslevCombes,Moiseyev:1998gjp,Moiseyev:2011,Myo:2014ypa}
treats resonances in a different way: by rotating the asymptotic coordinate
into the complex plane, the outgoing-wave condition is converted into the
square integrability, so that resonances become discrete eigenvalues of a
non-Hermitian operator, while the continuum is rotated away from the real
axis.
Combined with an expansion in square-integrable basis functions, typically
Gaussians~\cite{Hiyama:2003cu}, the resonance problem is reduced to a matrix
diagonalization; then, one diagonalization yields many resonances together
with the discretized continuum.
For Kerr black holes, complex scaling near infinity, combined with microlocal
methods at the horizon, has been used to define QNMs rigorously as the poles
of the meromorphically continued resolvent~\cite{Stucker:2024bgz} (see also
Ref.~\cite{Gajic:2024xrn}), and the complex integration paths mentioned above
rest on the same analytic continuation.
As a numerical method that expands the complex-scaled wave function in
square-integrable basis functions, however, the CSM has not been applied to
rotating black holes so far, as far as we know.
In our previous works, we applied the CSM to the QNMs of Schwarzschild and
Reissner--Nordstr\"om black holes~\cite{Ogawa:2026veu}, to de Sitter black
holes and their continuum response~\cite{Ogawa:2026sds}, and to black-hole
scattering near exceptional points~\cite{Morikawa:2026rlr}; see also
Ref.~\cite{Morikawa:2026tlr} for the relation between the languages of
quantum resonances and of black-hole ringdown.
In all these cases, the perturbation equation is of the Schr\"odinger type with
a frequency-independent potential, and the eigenvalue is $\omega^2$.

For the Kerr black hole, the situation is different.
After the separation of variables, the radial equation can still be written in
a Schr\"odinger-like form as follows:
\begin{align}
    \left[
        -
        \frac{\rmd^2}{\rmd r_*^2}
        +
        V(r;\omega)
    \right]
    \psi(r)
    =
    \omega^2 \psi(r),
\end{align}
where $r_*$ is the tortoise coordinate; the effective potential, however,
depends on the complex frequency $\omega$.
It does so in two ways, that is, explicitly through terms that are
polynomials in~$\omega$, and implicitly through the separation constant, which
is an eigenvalue of the spin-weighted spheroidal equation and depends on
$a\omega$.
If one uses the separated radial equation as it stands, the potential has to
be rebuilt for every trial frequency, and the QNMs have to be searched for one
at a time.

In this paper, we do not separate the angular dependence by spheroidal
harmonics; instead, we expand the Teukolsky variable in spin-weighted
spherical harmonics, which do not depend on~$\omega$.
Then, the terms of the Teukolsky operator proportional to
$a\omega\cos\vartheta$ and $a^2\omega^2\cos^2\vartheta$ appear as couplings
between angular channels, with coefficient matrices that are known in closed
form; this is the same expansion as in the spectral treatment of the angular
equation~\cite{Hughes:1999bq,Cook:2014cta} and in the coupled
$(1+1)$-dimensional formulations of the Teukolsky equation in the time
domain~\cite{Nunez:2010ra,Dolan:2012yt,Csukas:2019kcb}.
The resulting coupled-channel radial equation is a polynomial of second degree
in~$\omega$ with $\omega$-independent coefficients.
After the complex scaling of the tortoise coordinate and a Galerkin projection
onto a Gaussian basis, the QNM condition becomes a finite-dimensional
quadratic eigenvalue problem~\cite{Tisseur:2001}, which is linearized exactly
into a generalized eigenvalue problem of twice the dimension.
Thus, a single diagonalization yields Kerr QNMs with different multipole and
overtone numbers for a given azimuthal number $m$, together with the
discretized continuum, as in the Schwarzschild case; no initial guesses for
the frequencies are needed.
In this respect, our approach is close to the two-dimensional hyperboloidal
eigenvalue problem of Ref.~\cite{Assaad:2025nbv}.
The differences are as follows: we keep the Boyer--Lindquist time and the
standard radial functions, treat the angular dependence analytically through
the coupling matrices, and use a small Gaussian basis in double precision; the
eigenvalue problem is quadratic rather than linear in~$\omega$, and its
spectrum contains the rotated continua in addition to the QNMs.
Note that the eigenfunctions are square integrable on the contour, so that the
bilinear form of the complex-scaled problem can be used to normalize them.

There are two points that are specific to Kerr.
First, the potentials are rational functions of the Boyer--Lindquist radius
$r$, whereas the complex scaling acts on~$r_*$.
We therefore define $r$ on the complex contour by the analytic continuation of
the inverse tortoise map.
This map has branch points at the images of $r^2+a^2=0$, which limit the
rotation angle of a uniform scaling to $\theta<75.6^\circ$ in the
Schwarzschild limit and to larger values for $a>0$; for $a>0$, they are not
singular points of the Teukolsky equation but a property of the tortoise
coordinate.
Secondly, the horizon side is an asymptotic region with its own wave number,
$\omega-m\vsub{\Omega}{H}-\rmi s\kappa$, where $\vsub{\Omega}{H}$ and $\kappa$
are the angular velocity and the surface gravity of the horizon.
The complex-scaled spectrum therefore contains two rotated continua, and a
QNM is exposed only if the rotation satisfies a decay condition on each side.

The coupled-channel formulation leads to a larger matrix, since several
angular channels are retained, and the separability of the Kerr problem is no
longer used explicitly.
The separability is, however, useful as a check: a converged eigenvector
factorizes into a radial function times a vector in the space of angular
channels, from which the separation constant of the corresponding spheroidal
harmonic can be read off.
The QNMs themselves are identified by the stability of the eigenvalues under
changes of the rotation angle, as in the nonrotating case.

We test the method on the gravitational perturbations ($s=-2$) by comparing
with Leaver's method.
With 119 linearly independent Gaussians per channel and five or six angular
channels, the fundamental modes with $l=2$ and $3$, $m=2$ are reproduced to
about $10^{-10}M^{-1}$ at moderate spins and to better than
$4\times10^{-8}M^{-1}$ up to $a/M=0.99$; the $l=2$ modes with $m=0$ and $\pm1$
agree to $2\times10^{-10}$ in $2M\omega$ up to the nearly extremal spin
$a/M=0.9998$.
For $a/M=0.7$, the diagonalizations at three rotation angles have fifteen
stable eigenvalues in common, which are the modes with $l=2$, \dots, $6$ and
overtone numbers up to three; their accuracy is determined by the angular
truncation and by the angular distance of the mode from the rotated continua.
Scalar ($s=0$) and electromagnetic ($s=-1$) modes are reproduced with the same
accuracy.
With the present contours, however, the decay condition on the horizon side
restricts the overtones that can be exposed (Sect.~\ref{sec:overtones}).

Since the separability is not used, the method applies without change to
perturbation equations that do not separate.
As an example, we add to the Teukolsky operator a model perturbation that
depends on both $r$ and $\vartheta$, so that the equation no longer separates,
as is generically the case for the modified Teukolsky equations of theories
beyond general relativity~\cite{Li:2022pcy,Hussain:2022ins,Cano:2023tmv}.
Such non-separable problems have been treated with two-dimensional
solvers~\cite{Ghosh:2023etd,Pombo:2025urp,Ferrer-Sanchez:2026kqn}.
In the present framework, the perturbation adds one term to the matrices of
the quadratic eigenvalue problem, and the frequencies are obtained with the
same stability under changes of the rotation angle and of the angular
truncation as for Kerr.

The eigenvectors can also be used directly.
The matrices $A_0$, $A_1$, and $A_2$ of the quadratic eigenvalue problem are
complex symmetric, and the residue of $(A_0+\omega A_1+\omega^2A_2)^{-1}$ at a
QNM is the outer product of the eigenvector with itself, divided by a
normalization factor that is a single matrix element; this is nothing but
the discrete form of the bilinear
normalization of QNMs on a complex
contour~\cite{Leaver:1986gd,Zimmerman:2014aha,Green:2022htq,Motohashi:2024fwt,London:2026rsp}.
Note that the normalization itself is not new; in the CSM, it is obtained as a
single matrix element of finite-dimensional matrices, for the coupled-channel
problem and without a separate regularization.
We use it in two ways as follows:
(i) we compute the QNM excitation
factors~\cite{Leaver:1986gd,Berti:2006wq,Zhang:2013ksa,Oshita:2021iyn,Motohashi:2024fwt,Lo:2025njp,Kubota:2025hjk}
from the eigenvectors of the coupled-channel problem and compare them with the
values of Refs.~\cite{Motohashi:2024zenodo,Lo:2025njp};
(ii) we compute the first-order shifts of the QNM frequencies under a
perturbation of the
equation~\cite{Zimmerman:2014aha,Mark:2014aja,Hussain:2022ins,Motohashi:2024fwt,Lestingi:2026spt},
which are again matrix elements of the unperturbed eigenvectors, and compare
them with the frequencies of the non-separable model problem.

This paper is organized as follows.
In Sect.~\ref{sec:review}, we review the Teukolsky equation and the QNM
boundary conditions.
In Sect.~\ref{sec:coupled}, we give the coupled-channel formulation.
In Sect.~\ref{sec:csm}, we discuss the complex scaling, the decay conditions,
and the dilation of the operator, which requires the analytic continuation of
the inverse tortoise map.
In Sect.~\ref{sec:numerics}, we describe the Gaussian basis, the quadratic
eigenvalue problem, and the identification of QNMs.
In Sect.~\ref{sec:results}, we present numerical results for the frequencies,
including those of a non-separable model problem.
In Sect.~\ref{sec:eigenvectors}, we study the normalization of the
eigenvectors, the excitation factors, and the first-order perturbation theory.
Section~\ref{sec:conclusion} is devoted to conclusions.
In Appendices~\ref{app:angular}, \ref{app:tortoise}, and~\ref{app:gauss}, we
give the spin-weighted spherical harmonics with the angular coupling
coefficients, the analytic continuation of the inverse tortoise map, and the
matrix elements of the quadratic eigenvalue problem, respectively.
Throughout this paper, we use units $G=c=1$ and the time dependence
$\rme^{-\rmi\omega t}$, so that QNMs have $\im\omega<0$; unless stated
otherwise, frequencies are given in units of~$M^{-1}$.

\section{Teukolsky equation and quasinormal modes}
\label{sec:review}

\subsection{Teukolsky equation}

Let us consider the Kerr metric in the Boyer--Lindquist
coordinates~\cite{Boyer:1966qh} $(t,r,\vartheta,\varphi)$,
\begin{align}
\rmd s^2&=-\left(1-\frac{2Mr}{\Sigma}\right)\rmd t^2
-\frac{4Ma r\sin^2\vartheta}{\Sigma}\rmd t\, \rmd\varphi
+\frac{\Sigma}{\Delta}\rmd r^2+\Sigma\, \rmd\vartheta^2 \notag \\
&\qquad{}
+\left(r^2+a^2+\frac{2Ma^2 r\sin^2\vartheta}{\Sigma}\right)
\sin^2\vartheta\, \rmd\varphi^2,
\label{eq:kerr-metric}
\end{align}
with
\begin{align}
\Sigma&=r^2+a^2\cos^2\vartheta,&
\Delta&=r^2-2Mr+a^2=(r-r_+)(r-r_-),&
r_\pm&=M\pm\sqrt{M^2-a^2},
\end{align}
where $M$ is the mass, and $a$ ($0\le a<M$) is the angular momentum per unit
mass; we refer to the dimensionless ratio $a/M$ as the spin of the black hole.
The angular velocity and the surface gravity of the outer horizon $r_+$ are
given by
\begin{align}
\vsub{\Omega}{H}=\frac{a}{2Mr_+},\qquad
\kappa=\frac{r_+-r_-}{4Mr_+},
\label{eq:omegaH-kappa}
\end{align}
respectively.
Scalar ($s=0$), electromagnetic ($s=\pm1$), and gravitational ($s=\pm2$)
perturbations are described by a single master variable $\Psi$ of spin weight
$s$, which obeys the Teukolsky
equation~\cite{Teukolsky:1972my,Teukolsky:1973ha}
\begin{align}
&\left[\frac{(r^2+a^2)^2}{\Delta}-a^2\sin^2\vartheta\right]
\frac{\partial^2\Psi}{\partial t^2}
+\frac{4Mar}{\Delta}\frac{\partial^2\Psi}{\partial t\,\partial\varphi}
+\left[\frac{a^2}{\Delta}-\frac{1}{\sin^2\vartheta}\right]
\frac{\partial^2\Psi}{\partial\varphi^2}
\notag\\
&-\Delta^{-s}\frac{\partial}{\partial r}
\left(\Delta^{s+1}\frac{\partial\Psi}{\partial r}\right)
-\frac{1}{\sin\vartheta}\frac{\partial}{\partial\vartheta}
\left(\sin\vartheta\frac{\partial\Psi}{\partial\vartheta}\right)
-2s\left[\frac{a(r-M)}{\Delta}+\frac{\rmi\cos\vartheta}{\sin^2\vartheta}\right]
\frac{\partial\Psi}{\partial\varphi}
\notag\\
&-2s\left[\frac{M(r^2-a^2)}{\Delta}-r-\rmi a\cos\vartheta\right]
\frac{\partial\Psi}{\partial t}
+\left(s^2\cot^2\vartheta-s\right)\Psi=0.
\label{eq:teukolsky}
\end{align}

\subsection{Separation of variables}

In the standard way, the master variable is separated into the following form:
\begin{align}
\Psi(t,r,\vartheta,\varphi)
=\rme^{-\rmi\omega t}\rme^{\rmi m\varphi}S(\vartheta)R(r).
\label{eq:separation}
\end{align}
Substituting Eq.~\eqref{eq:separation} into Eq.~\eqref{eq:teukolsky},
the angular function obeys the spin-weighted spheroidal equation
\begin{align}
\frac{1}{\sin\vartheta}\frac{\rmd}{\rmd\vartheta}
\left(\sin\vartheta\frac{\rmd S}{\rmd\vartheta}\right)
+\left[a^2\omega^2\cos^2\vartheta-2a\omega s \cos\vartheta
-\frac{(m+s\cos\vartheta)^2}{\sin^2\vartheta}+s+A\right]S=0,
\label{eq:angular}
\end{align}
and the radial function obeys
\begin{align}
\Delta^{-s}\frac{\rmd}{\rmd r}\left(\Delta^{s+1}\frac{\rmd R}{\rmd r}\right)
+\left[\frac{K^2-2\rmi s(r-M)K}{\Delta}+4\rmi s \omega r-\lambda\right]R=0,
\label{eq:radial}
\end{align}
where
\begin{align}
K=(r^2+a^2)\omega-am,\qquad
\lambda=A+a^2\omega^2-2am\omega .
\label{eq:K-lambda}
\end{align}
The regularity of~$S$ at $\vartheta=0$ and $\pi$ selects a discrete set of
separation constants $A={}_{s}A_{lm}(a\omega)$, labeled by
$l\ge\max(|s|,|m|)$, with
${}_{s}A_{lm}\to l(l+1)-s(s+1)$ for $a\omega\to0$.
For $a\omega\neq0$, the separation constant is a non-trivial function of the
complex frequency, so that Eqs.~\eqref{eq:angular} and~\eqref{eq:radial}
have to be solved together.

\subsection{Quasinormal modes}

The tortoise coordinate $r_*$ is defined by
\begin{align}
\frac{\rmd r_*}{\rmd r}=\frac{r^2+a^2}{\Delta},
\label{eq:tortoise-def}
\end{align}
which maps the exterior region $r_+<r<\infty$ to $-\infty<r_*<\infty$.
QNMs are solutions that are purely ingoing at the horizon and purely outgoing
at infinity~\cite{Teukolsky:1973ha}:
\begin{align}
R\sim
\begin{cases}
\Delta^{-s}\,\rme^{-\rmi \vsub{k}{H} r_*}, & r_*\to-\infty,\\[2pt]
r^{-2s-1}\,\rme^{+\rmi\omega r_*}, & r_*\to+\infty,
\end{cases}
\qquad
\vsub{k}{H}=\omega-m\vsub{\Omega}{H} .
\label{eq:qnm-bc}
\end{align}
These conditions are satisfied only for a discrete set of complex frequencies
$\omega_{lmn}$, where $n=0$, $1$, $2$, \dots is the overtone number in order of
increasing damping.
The QNM frequencies come in pairs: if $\omega$ is a QNM frequency for
$(l,m)$ with separation constant $A$, then $-\omega^*$ is a QNM frequency
for $(l,-m)$ with separation constant $A^*$~\cite{Leaver:1985ax}.
It therefore suffices to consider $\re\omega>0$ for both signs of~$m$.

As a benchmark, we use Leaver's continued-fraction
method~\cite{Leaver:1985ax} (see, e.g., Ref.~\cite{Ogawa:2026veu} for a
summary in the spherically symmetric case); our implementation is described in
Sect.~\ref{sec:results}.
In this method, as in any method based on Eqs.~\eqref{eq:angular}
and~\eqref{eq:radial}, the frequency enters the radial equation non-linearly
through $K$ and $\lambda$, and implicitly through $A={}_{s}A_{lm}(a\omega)$.
Thus, the QNM condition in this form is not a matrix eigenvalue problem; in
the next section, we rewrite it as a coupled-channel problem.

\section{Coupled-channel formulation}
\label{sec:coupled}

\subsection{Expansion in spin-weighted spherical harmonics}

The axial symmetry of the Kerr geometry still allows us to fix the azimuthal
number $m$.
For a solution $\Psi=\rme^{-\rmi\omega t}\Phi(r,\vartheta,\varphi)$ with
$\Phi\propto\rme^{\rmi m\varphi}$, Eq.~\eqref{eq:teukolsky} becomes
\begin{align}
\biggl[
\Delta^{-s}\frac{\partial}{\partial r}
\left(\Delta^{s+1}\frac{\partial}{\partial r}\right)
+\frac{K^2-2\rmi s(r-M)K}{\Delta}+4\rmi s\omega r+2am\omega-a^2\omega^2
\notag\\
+\mathcal{L}_s
+a^2\omega^2\cos^2\vartheta-2a\omega s\cos\vartheta
\biggr]\Phi=0,
\label{eq:teukolsky-fourier}
\end{align}
with the angular operator
\begin{align}
\mathcal{L}_s
=\frac{1}{\sin\vartheta}\frac{\partial}{\partial\vartheta}
\left(\sin\vartheta\frac{\partial}{\partial\vartheta}\right)
-\frac{(m+s\cos\vartheta)^2}{\sin^2\vartheta}+s .
\end{align}
The eigenfunctions of $\mathcal{L}_s$ are the spin-weighted spherical
harmonics~\cite{Newman:1966ub,Goldberg:1966uu} (Appendix~\ref{app:angular}),
\begin{align}
\mathcal{L}_s\,\sY{j}{m}=-\Lambda_j\,\sY{j}{m},\qquad
\Lambda_j=j(j+1)-s(s+1),\qquad j\ge\jmin\equiv\max(|s|,|m|),
\end{align}
which are independent of~$\omega$ and orthonormal on the sphere.
Instead of the separation~\eqref{eq:separation}, we expand $\Phi$ as follows:
\begin{align}
\Phi(r,\vartheta,\varphi)=\sum_{j=\jmin}^{\jmax}R_j(r)\,\sY{j}{m}(\vartheta,\varphi),
\label{eq:expansion}
\end{align}
where $\jmax$ truncates the angular basis.
In Eq.~\eqref{eq:teukolsky-fourier}, the only terms that are not diagonal
in~$j$ are those with $\cos\vartheta$ and $\cos^2\vartheta$.
Their matrix elements
\begin{align}
C^{(1)}_{jj'}=\int\rmd\Omega\;\sY{j}{m}^{*}\,\cos\vartheta\;\sY{j'}{m},\qquad
C^{(2)}_{jj'}=\int\rmd\Omega\;\sY{j}{m}^{*}\,\cos^2\vartheta\;\sY{j'}{m}
\label{eq:C-def}
\end{align}
follow from the recurrence relation
\begin{align}
\cos\vartheta\;\sY{j}{m}
=\alpha_{j+1}\,\sY{j+1,}{m}+\beta_j\,\sY{j}{m}+\alpha_j\,\sY{j-1,}{m},
\label{eq:cos-recurrence}
\end{align}
with
\begin{align}
\alpha_j=\sqrt{\frac{(j^2-m^2)(j^2-s^2)}{j^2(2j-1)(2j+1)}},\qquad
\beta_j=-\frac{sm}{j(j+1)},
\label{eq:alpha-beta}
\end{align}
and $\alpha_{\jmin}=0$ ($\beta_0=0$ for $s=m=0$); see
Appendix~\ref{app:angular}.
Hence, $C^{(1)}$ is real, symmetric, and tridiagonal,
\begin{align}
C^{(1)}_{jj}=\beta_j,\qquad C^{(1)}_{j,j+1}=C^{(1)}_{j+1,j}=\alpha_{j+1},
\end{align}
and $C^{(2)}$ is real, symmetric, and pentadiagonal,
\begin{align}
C^{(2)}_{jj}=\alpha_j^2+\beta_j^2+\alpha_{j+1}^2,\qquad
C^{(2)}_{j,j+1}=\alpha_{j+1}(\beta_j+\beta_{j+1}),\qquad
C^{(2)}_{j,j+2}=\alpha_{j+1}\alpha_{j+2}.
\label{eq:C2}
\end{align}
Note that we use the exact projection~\eqref{eq:C2} of $\cos^2\vartheta$ onto
the truncated basis; it differs from the square of the truncated $C^{(1)}$ in
the element $j=j'=\jmax$, because the latter omits the intermediate channel
$\jmax+1$.

Projecting Eq.~\eqref{eq:teukolsky-fourier} onto $\sY{j}{m}$ gives the
coupled radial equations
\begin{align}
\Delta^{-s}\frac{\rmd}{\rmd r}\left(\Delta^{s+1}\frac{\rmd R_j}{\rmd r}\right)
+\left[\frac{K^2-2\rmi s(r-M)K}{\Delta}+4\rmi s \omega r+2am\omega-a^2\omega^2\right]R_j
\notag\\
-\sum_{j'}\calA_{jj'}(\omega)R_{j'}=0,
\label{eq:radial-coupled}
\end{align}
where
\begin{align}
\calA(\omega)=\Lambda+2as\omega\, C^{(1)}-a^2\omega^2 C^{(2)},\qquad
\Lambda=\diag(\Lambda_j).
\label{eq:B-matrix}
\end{align}
Comparison with Eqs.~\eqref{eq:radial} and~\eqref{eq:K-lambda} shows that the
separation constant $A$ of the separated radial equation is replaced by the
matrix $\calA(\omega)$.
In fact, inserting $S=\sum_j v_j\,\sY{j}{m}$ into Eq.~\eqref{eq:angular} gives
$\calA(\omega)v=Av$, so that the eigenvalues of $\calA(\omega)$ are the separation
constants ${}_{s}A_{lm}(a\omega)$ and its eigenvectors are the expansion
coefficients of the spheroidal harmonics; this is the spectral method for the
angular equation~\cite{Hughes:1999bq,Cook:2014cta}.
The coupled system~\eqref{eq:radial-coupled} is therefore equivalent to the
separated equations for $\jmax\to\infty$, and every solution has the
factorized form $R_j(r)=v_jR(r)$.
Note that the transcendental function ${}_{s}A_{lm}(a\omega)$ does not appear
in Eq.~\eqref{eq:radial-coupled}: all the coefficients are polynomials of at
most second degree in~$\omega$ as follows:
\begin{align}
\sum_{j'}\left[H^{(0)}_{jj'}+\omega H^{(1)}_{jj'}+\omega^2H^{(2)}_{jj'}\right]R_{j'}=0,
\label{eq:H-pencil}
\end{align}
with
\begin{align}
H^{(0)}_{jj'}&=\delta_{jj'}\left[
\Delta^{-s}\frac{\rmd}{\rmd r}\left(\Delta^{s+1}\frac{\rmd}{\rmd r}\right)
-\Lambda_j+\frac{a^2m^2+2\rmi sam(r-M)}{\Delta}\right],\\
H^{(1)}_{jj'}&=\delta_{jj'}\left[
-\frac{2amP+2\rmi s(r-M)P}{\Delta}+4\rmi sr+2am\right]-2as\,C^{(1)}_{jj'},\\
H^{(2)}_{jj'}&=\delta_{jj'}\left[\frac{P^2}{\Delta}-a^2\right]+a^2C^{(2)}_{jj'},
\end{align}
where
\begin{align}
P\equiv r^2+a^2 .
\end{align}
For $a=0$, the channels decouple.

\subsection{Liouville transformation}

To remove the first derivative, we use the tortoise
coordinate~\eqref{eq:tortoise-def} and set
\begin{align}
R_j(r)=\frac{\chi_j(r_*)}{\sqrt{P\Delta^{s}}} .
\end{align}
Multiplying Eq.~\eqref{eq:H-pencil} by $\Delta/P^2$, we obtain
\begin{align}
\frac{\rmd^2\chi_j}{\rmd r_*^2}
+\sum_{j'}\left[V^{(0)}_{jj'}(r)+\omega V^{(1)}_{jj'}(r)+\omega^2V^{(2)}_{jj'}(r)\right]\chi_{j'}=0,
\label{eq:coupled-schrodinger}
\end{align}
with the potential matrices
\begin{align}
V^{(0)}&=f_0\,\mathbf{1}-F\Lambda, &
V^{(1)}&=f_1\,\mathbf{1}-2asF\,C^{(1)}, &
V^{(2)}&=\mathbf{1}-a^2F\left(\mathbf{1}-C^{(2)}\right),
\label{eq:V-matrices}
\end{align}
and the three radial functions
\begin{align}
F&=\frac{\Delta}{P^2},\label{eq:F}\\
f_0&=\frac{a^2m^2+2\rmi sam(r-M)}{P^2}-W,\qquad
W=\frac12\frac{\rmd h}{\rmd r_*}+\frac{h^2}{4},\qquad
h=\frac{2r\Delta}{P^2}+\frac{2s(r-M)}{P},\label{eq:f0}\\
f_1&=-\frac{2am+2\rmi s(r-M)}{P}+\frac{\Delta(4\rmi sr+2am)}{P^2}.\label{eq:f1}
\end{align}
Here $h=\rmd\ln(P\Delta^s)/\rmd r_*$, and
$\rmd h/\rmd r_*=(\Delta/P)\,\rmd h/\rmd r$ is a rational function of~$r$.
All potentials are rational functions of~$r$ whose only singularities in the
finite complex $r$ plane are poles at $P=0$, that is, at $r=\pm\rmi a$.

Let us consider two limits.
For $a=0$ and $s=0$, Eq.~\eqref{eq:coupled-schrodinger} reduces to the
Regge--Wheeler equation of a scalar field,
$V^{(1)}=0$, $V^{(2)}=1$, and
$V^{(0)}_{jj}=-(1-2M/r)[j(j+1)/r^2+2M/r^3]$.
For $a=0$ and $s\neq0$, the channels decouple but
$f_1=2\rmi s(r-3M)/r^2$ does not vanish: Eq.~\eqref{eq:coupled-schrodinger}
is then the Bardeen--Press equation~\cite{Bardeen:1973xb} in Liouville form,
which remains quadratic in~$\omega$.
Thus, the Schwarzschild limit with $s=-2$ already tests the treatment of the
frequency dependence, independently of the channel coupling.

The boundary conditions are determined by the asymptotic behavior of the
potentials.
Near the horizon, $F\to0$, $f_1\to-2(m\vsub{\Omega}{H}+\rmi s\kappa)$, and
$f_0\to(m\vsub{\Omega}{H}+\rmi s\kappa)^2$, with corrections of order
$\rme^{2\kappa r_*}$, so that
\begin{align}
V^{(0)}+\omega V^{(1)}+\omega^2V^{(2)}\;\to\;\kH^2\,\mathbf{1}
\quad(r_*\to-\infty),\qquad
\kH\equiv\omega-m\vsub{\Omega}{H}-\rmi s\kappa .
\label{eq:kH}
\end{align}
At infinity, $V^{(2)}\to\mathbf{1}$, $V^{(1)}\to(2\rmi s/r)\mathbf{1}$, and
$V^{(0)}=O(r^{-2})$.
The QNM boundary conditions~\eqref{eq:qnm-bc} therefore read
\begin{align}
\chi_j\sim
\begin{cases}
\rme^{-\rmi\kH r_*}, & r_*\to-\infty,\\[2pt]
r^{-s}\,\rme^{+\rmi\omega r_*}, & r_*\to+\infty .
\end{cases}
\label{eq:chi-bc}
\end{align}
The shift $-\rmi s\kappa$ in the horizon wave number originates from the
factor $\Delta^{-s/2}$ of the Liouville transformation, and the power $r^{-s}$
at infinity reflects the long-range term $2\rmi s\omega/r$ of the potential.

\section{Complex scaling}
\label{sec:csm}

\subsection{Complex contours and decay conditions}

Let us continue Eq.~\eqref{eq:coupled-schrodinger} from the real $r_*$ axis to
a contour in the complex $r_*$ plane,
\begin{align}
r_*\;\to\;z(u),\qquad q(u)\equiv\frac{\rmd z}{\rmd u},\qquad u\in\bbR.
\end{align}
On the contour, the equation reads
\begin{align}
\frac{1}{q}\frac{\rmd}{\rmd u}\left(\frac{1}{q}\frac{\rmd\chi}{\rmd u}\right)
+\left[V^{(0)}+\omega V^{(1)}+\omega^2V^{(2)}\right]_{r=r(z(u))}\chi=0,
\label{eq:scaled-equation}
\end{align}
where $\chi(u)$ stands for the vector of the continued functions
$\chi_j(z(u))$, and $r(z)$ is the analytic continuation of the inverse of
$r_*(r)$, discussed in Sect.~\ref{sec:inverse-map}.
In this paper, we use the uniform scaling of the standard CSM,
\begin{align}
z(u)=\rme^{\rmi\theta}u,\qquad q=\rme^{\rmi\theta},
\label{eq:uniform}
\end{align}
which rotates the whole axis about the point $r_*=0$; the general notation
$z(u)$, $q(u)$ is kept because it makes the weak form below independent of
this choice.
According to Eq.~\eqref{eq:chi-bc}, a QNM solution behaves as
$\exp(\rmi\omega\rme^{\rmi\theta}u)$ for $u\to+\infty$ and as
$\exp(-\rmi\kH\rme^{\rmi\theta}u)$ for $u\to-\infty$, up to powers of~$u$.
It is square integrable on the contour if and only if
\begin{align}
0<\theta+\arg\omega<\pi
\qquad\text{and}\qquad
0<\theta+\arg\kH<\pi
\label{eq:decay-conditions}
\end{align}
(modulo $2\pi$).
For a mode with $\re\omega>0$ and $\im\omega<0$, the first condition is the
familiar one, $\theta>-\arg\omega$.
The second condition has no counterpart in problems with a single asymptotic
region.
For $s<0$ and a weakly damped mode, $\im\kH=\im\omega-s\kappa$ is positive,
and the ingoing solution decays at the horizon even on the real axis.
For stronger damping, $\im\kH<0$, and a rotation $\theta>-\arg\kH$ is
required if $\re\kH>0$.
If $\re\kH<0$ as well, that is, $\re\omega<m\vsub{\Omega}{H}$, the horizon side would
have to be rotated by a negative angle, which requires different angles on
the two sides as in exterior complex scaling~\cite{Simon1979ECS}.
All modes considered in this paper are exposed by uniform rotations.

The solutions that are bounded but not decaying on the contour form the
continuous spectrum of the complex-scaled problem.
From the asymptotic wave numbers we expect two rotated continua,
\begin{align}
\omega=\rme^{-\rmi\theta}\rho
\qquad\text{and}\qquad
\omega=m\vsub{\Omega}{H}+\rmi s\kappa+\rme^{-\rmi\theta}\rho,
\qquad \rho\in\bbR,
\label{eq:continua}
\end{align}
which pass through the origin and through the horizon threshold
$m\vsub{\Omega}{H}+\rmi s\kappa$, respectively.
Note that the continua are straight lines through the thresholds, not
half-lines starting at them as in the standard CSM.
For a Schr\"odinger equation, the eigenvalue is the square of the wave
number, so that the two signs of the wave number give the same eigenvalue,
and the continuum is the half-line $\rme^{-2\rmi\theta}\rho^2$ with $\rho\ge0$.
Here, the eigenvalue $\omega$ is linear in the asymptotic wave numbers
$\omega$ and $\kH$, so that the two signs of~$\rho$ give different eigenvalues.
The half of the continuum at infinity with $\rho<0$ lies at $\re\omega<0$.
The half of the horizon continuum with $\rho<0$ has $\re\kH<0$, that is,
$\re\omega<m\vsub{\Omega}{H}$; for $\theta=0$, it is the half-line
$\im\omega=s\kappa$, $\re\omega<m\vsub{\Omega}{H}$, whose real part covers the
superradiant range $0<\re\omega<m\vsub{\Omega}{H}$, where the real parts
of~$\omega$ and of the horizon wave number $\vsub{k}{H}$ in
Eq.~\eqref{eq:qnm-bc} have opposite signs.
For $m>0$, the threshold lies at $\re\omega>0$, and this half of the horizon
continuum extends from it to the upper left in the $\omega$ plane
(Fig.~\ref{fig:spectrum}).
The QNMs that satisfy the conditions~\eqref{eq:decay-conditions} appear as
isolated eigenvalues that do not move when the contour is changed.
We find this structure numerically in Sect.~\ref{sec:results}; a rigorous
spectral analysis is a future problem.

\subsection{Dilation of the operator}
\label{sec:inverse-map}

The complex scaling requires an analytic continuation, which can be carried
out in two ways.
Let us consider the matrix element of a radial function $U$ of the
potentials~\eqref{eq:V-matrices} between two square-integrable functions
$\phi_p(u)$ and $\phi_{p'}(u)$ of the real parameter for the uniform
scaling~\eqref{eq:uniform},
\begin{align}
\int\rmd u\;\rme^{\rmi\theta}\phi_p(u)\,U\bigl(r(\rme^{\rmi\theta}u)\bigr)\,\phi_{p'}(u)
=\int\rmd x\;\phi_p(\rme^{-\rmi\theta}x)\,U\bigl(r(x)\bigr)\,\phi_{p'}(\rme^{-\rmi\theta}x).
\label{eq:dilation}
\end{align}
On the left-hand side, the operator is dilated; that is, the potential is
evaluated at the points $z=\rme^{\rmi\theta}u$ of the complex contour.
On the right-hand side, which is obtained by rotating the integration path
back to the real axis, $u=\rme^{-\rmi\theta}x$, the basis functions are
dilated instead, and the potential is needed only for real $r_*=x$.
The two sides are equal if the integrand is analytic between the two paths
and the integral on the right-hand side converges.

In our previous work~\cite{Ogawa:2026veu}, we dilated the Gaussian basis.
For a Gaussian $\exp[-\nu(u-d)^2]$, the dilated function
$\exp[-\nu(\rme^{-\rmi\theta}x-d)^2]$ decays for $x\to\pm\infty$ only if
$\re(\nu\rme^{-2\rmi\theta})>0$; for a real range, $\nu>0$, this requires
$\theta<45^\circ$.
The higher overtones in Sect.~\ref{sec:overtones}, however, require rotation
angles above $45^\circ$.
In this paper, we dilate the operator.
Then, the basis functions depend only on the real parameter $u$ and decay for
every $\theta$, so that there is no bound at $45^\circ$.
Instead, we need the potentials on the complex contour, that is, the inverse
function $r(z)$ of the tortoise coordinate, continued analytically from the
real axis.

Integrating Eq.~\eqref{eq:tortoise-def} gives
\begin{align}
r_*(r)=r+\frac{1}{2\kappa_+}\ln\frac{r-r_+}{M}
-\frac{1}{2\kappa_-}\ln\frac{r-r_-}{M}+c_0,\qquad
\kappa_\pm=\frac{r_+-r_-}{4Mr_\pm},
\label{eq:tortoise}
\end{align}
where $\kappa_+=\kappa$.
We fix the constant $c_0$ by $r_*(r_0)=0$, where $r_0$ is the maximum of
$F=\Delta/P^2$ outside the horizon, that is, the root of
\begin{align}
r^3-3Mr^2+a^2r+Ma^2=0
\end{align}
with $r>r_+$; $r_0=3M$ for $a=0$ and $r_0\to(1+\sqrt2)M$ for $a\to M$.
Then, the origin of the complex scaling and of the Gaussian basis is in the
region of the potential barrier.

The function $r(z)$ cannot be continued to the whole complex $z$ plane.
Since the Liouville transformation makes $r_*$, rather than $r$, the
independent variable, $r(z)$ has branch points at the images of $r=\pm\rmi a$,
where $\rmd r_*/\rmd r=P/\Delta$ vanishes; for $a>0$, these are not singular
points of the radial Teukolsky equation.
The branch points closest to the real axis are
$z=\vsub{x}{s}\pm\rmi\vsub{y}{s}$ with $\vsub{x}{s}<0$, and a contour can be
reached from the real axis only if it passes between them.
For the uniform scaling, this gives the bound
\begin{align}
\theta<\vsub{\theta}{max}=\arctan\frac{\vsub{y}{s}}{|\vsub{x}{s}|}.
\label{eq:theta-max}
\end{align}
Numerically, $\vsub{\theta}{max}=75.6^\circ$ for $a=0$, $79.1^\circ$ for
$a=0.5M$, $82.1^\circ$ for $a=0.7M$, $86.6^\circ$ for $a=0.9M$, and
$89.6^\circ$ for $a=0.99M$.
We give the explicit forms of $\vsub{x}{s}$ and $\vsub{y}{s}$, the derivation
of Eq.~\eqref{eq:theta-max} with an illustration of the contours
(Fig.~\ref{fig:contours}), and the numerical continuation of $r(z)$ in
Appendix~\ref{app:tortoise}.
In the present approach, the rotation angle is restricted only by
Eq.~\eqref{eq:theta-max}, and we choose it according to the decay
conditions~\eqref{eq:decay-conditions}.

\subsection{Weak form}

Let $\phi_p(u)$ be a set of square-integrable functions of the real
contour parameter.
Multiplying Eq.~\eqref{eq:scaled-equation} by $q\,\phi_p$, integrating
over $u$, and integrating by parts, we obtain for
$\chi_j(z(u))=\sum_{p'}c_{jp'}\phi_{p'}(u)$ the algebraic system
\begin{align}
\calP(\omega)\,c\equiv\left(A_0+\omega A_1+\omega^2A_2\right)c=0,
\label{eq:qep}
\end{align}
with
\begin{align}
[A_0]_{jp,j'p'}&=\delta_{jj'}\left(T_{pp'}+[M_{f_0}]_{pp'}\right)-\Lambda_j\delta_{jj'}[M_F]_{pp'},\notag\\
[A_1]_{jp,j'p'}&=\delta_{jj'}[M_{f_1}]_{pp'}-2as\,C^{(1)}_{jj'}[M_F]_{pp'},\label{eq:A-matrices}\\
[A_2]_{jp,j'p'}&=\delta_{jj'}S_{pp'}+a^2\left(C^{(2)}_{jj'}-\delta_{jj'}\right)[M_F]_{pp'},\notag
\end{align}
and the radial matrices
\begin{align}
S_{pp'}&=\int\rmd u\;q\,\phi_p\phi_{p'},\qquad
T_{pp'}=-\int\rmd u\;\frac{1}{q}\,\frac{\rmd\phi_p}{\rmd u}\frac{\rmd\phi_{p'}}{\rmd u},\notag\\
[M_U]_{pp'}&=\int\rmd u\;q\,\phi_p\,U\bigl(r(z(u))\bigr)\,\phi_{p'},
\label{eq:radial-matrices}
\end{align}
for $U=F$, $f_0$, $f_1$.
No complex conjugation appears in these bilinear forms (the
c-product~\cite{Moiseyev:1998gjp,Moiseyev:2011}); all matrices are complex
symmetric.
We call $\calP(\omega)$, which is a polynomial of second degree in~$\omega$
with matrix coefficients, the matrix pencil of the quadratic eigenvalue
problem~\cite{Tisseur:2001}.
The same radial basis is used in all channels, so that the angular coupling
enters only through the constant matrices $C^{(1)}$ and $C^{(2)}$, and only
three scalar potential matrices have to be integrated.

\section{Numerical method}
\label{sec:numerics}

\subsection{Gaussian basis}

As the radial basis, we use Gaussians of the contour parameter on the basis of
the Gaussian expansion method~\cite{Hiyama:2003cu},
\begin{align}
\phi_{ik}^{(\pm)}(u)=\exp\left[-\nu_i^{(\pm)}\left(u-d_{ik}\right)^2\right],
\qquad
\nu_i^{(\pm)}=\frac{1\pm\rmi\xi}{b_i^2},
\qquad
d_{ik}=k\,\eta\,b_i,
\label{eq:basis}
\end{align}
with ranges in geometric progression,
\begin{align}
b_i=\vsub{b}{min}\left(\frac{\vsub{b}{max}}{\vsub{b}{min}}\right)^{(i-1)/(N_b-1)}
\qquad\text{($i=1$, \dots, $N_b$)},
\end{align}
and centers labeled by integers $k\in\mathcal{K}$.
Shifted centers are needed because the problem is posed on the whole line and
has no reflection symmetry: Gaussians centered at the origin alone span only
even functions.
By choosing the centers proportional to the ranges, narrow Gaussians are
distributed densely around the potential barrier, whereas broad ones extend
toward both asymptotic regions.
This choice also keeps the overlap between neighboring normalized Gaussians of
the same range independent of the range parameter.
The complex ranges~\cite{Ohtsubo:2013} supply the oscillatory behavior of the
rotated wave functions; $\xi$ is a fixed parameter of the basis.
The basis does not depend on~$\omega$, so that the quadratic structure of
Eq.~\eqref{eq:qep} is preserved.
Unless stated otherwise, we use
\begin{align}
N_b=16,\quad \vsub{b}{min}=0.5M,\quad \vsub{b}{max}=40M,\quad
\mathcal{K}=\{0,\pm1,\pm2\},\quad \eta=1,\quad \xi=1,
\label{eq:default-basis}
\end{align}
that is, 160 Gaussians.

Such a basis is nearly linearly dependent.
We label the Gaussians by a single index $\mu$ and remove the redundant
directions with the Hermitian Gram matrix of the normalized Gaussians on the
real parameter line, $G_{\mu\mu'}=\int\rmd u\,\phi_\mu^*\phi_{\mu'}$, by
discarding its eigenvectors with
eigenvalues below $\varepsilon$ times the largest one and using the remaining
canonically orthogonalized functions as the radial basis.
For $\varepsilon=10^{-10}$, 119 of the 160 functions of the
basis~\eqref{eq:default-basis} are retained.
The Hermitian product is used only for this selection; the matrices of
Eq.~\eqref{eq:qep} are transformed with the c-product, $Q\to X^{T}QX$.
With $\vsub{N}{c}=\jmax-\jmin+1$ channels and $\vsub{N}{r}$ retained radial functions, the
dimension of Eq.~\eqref{eq:qep} is $D=\vsub{N}{c}\vsub{N}{r}$.

\subsection{Matrix elements}
\label{sec:matrix-elements}

For the uniform scaling, $S=\rme^{\rmi\theta}S^{(0)}$ and
$T=-\rme^{-\rmi\theta}T^{(0)}$, where the overlap $S^{(0)}$ and the derivative
overlap $T^{(0)}$ of the Gaussians on the real line are evaluated
analytically.
The potential matrices $M_F$, $M_{f_0}$, and $M_{f_1}$ are evaluated
numerically.

For the numerical integration, we divide the integration interval into
subintervals of width $\vsub{b}{min}/2$ and employ an eight-point
Gauss--Legendre quadrature in each subinterval.
The width is chosen to resolve the spatial variation of the narrowest
Gaussians.
The integration interval extends to five range parameters from the center of
every Gaussian, so that their amplitudes are negligible outside this interval.
For the basis~\eqref{eq:default-basis}, the resulting interval is
$|u|\le280M$, with 17920 quadrature points in total.
The radius $r(z(u))$ at each quadrature point is obtained as described in
Appendix~\ref{app:tortoise}.
All matrix elements are given explicitly in Appendix~\ref{app:gauss}.
The convergence with respect to the numerical integration is examined in
Sect.~\ref{sec:convergence}.

\subsection{Quadratic eigenvalue problem}
\label{sec:qep}

Equation~\eqref{eq:qep} is a quadratic eigenvalue
problem~\cite{Tisseur:2001}.
We write it as the generalized linear eigenvalue problem of dimension $2D$ for
the vector $(c,\omega c)$ as follows:
\begin{align}
\begin{pmatrix}0&\mathbf{1}\\-A_0&-A_1\end{pmatrix}
\begin{pmatrix}c\\\omega c\end{pmatrix}
=\omega
\begin{pmatrix}\mathbf{1}&0\\0&A_2\end{pmatrix}
\begin{pmatrix}c\\\omega c\end{pmatrix},
\label{eq:linearization}
\end{align}
which has the same finite eigenvalues as Eq.~\eqref{eq:qep}; neither $A_0$ nor
$A_2$ has to be inverted.
We solve it with the QZ algorithm~\cite{Moler:1973} for dense matrices and
discard infinite eigenvalues.
For every eigenpair we return to the original problem and compute the
backward error~\cite{Tisseur:2001}
\begin{align}
\varrho(\omega,c)=\frac{\|\calP(\omega)c\|}
{\left(\|A_0\|+|\omega|\|A_1\|+|\omega|^2\|A_2\|\right)\|c\|},
\label{eq:backward-error}
\end{align}
which is of order $10^{-16}$--$10^{-15}$ for the eigenvalues discussed below.
It measures how accurately the finite-dimensional problem is solved, not the
discretization error of the method, which is much larger; the latter is
assessed in Sects.~\ref{sec:results} and~\ref{sec:excitation} by comparison
with independent calculations and by varying the angular truncation, the
basis, the quadrature, and the contour.
An eigenpair can be refined by the Newton iteration on $\calP(\omega)c=0$ with
a normalization condition on~$c$; for the frequencies of
Sect.~\ref{sec:results}, this was not necessary, and we use it for the
eigenvectors in Sect.~\ref{sec:eigenvectors}.
The method is implemented in Julia~\cite{Bezanson:2017}.
A calculation with $D=595$ takes about $\unit{12}{s}$, and one with $D=714$
about $\unit{20}{s}$ on a workstation, including the construction of the
matrices.

\subsection{Identification of quasinormal modes}
\label{sec:identification}

The $2D$ eigenvalues of Eq.~\eqref{eq:linearization} comprise QNMs and the
discretized continua~\eqref{eq:continua}.
We characterize every eigenpair by the following quantities:
\begin{enumerate}
\item The backward error~\eqref{eq:backward-error}.
\item The decay margins, that is, the angular distances by which
$\theta+\arg\omega$ and $\theta+\arg\kH$ lie inside the interval
$(0,\pi)$ of Eq.~\eqref{eq:decay-conditions}.
The rotated continua have margin zero.
\item The separability.
Although our coupled-channel formulation does not assume the separation of
variables, the Teukolsky equation for the Kerr black hole is separable.
We therefore examine whether the eigenfunctions obtained from the
coupled-channel calculation reproduce this property.
If the radial and angular parts of the wave function are separable, the
expansion coefficients can be factorized as $c_{jp}=v_j\tilde{c}_p$, where $j$
and $p$ denote the channel and radial basis indices, respectively; that is,
the matrix of the coefficients has rank one.
To quantify the separability, we arrange the components $c_{jp}$ of each
eigenvector obtained by the QZ algorithm in an
$\vsub{N}{c}\times\vsub{N}{r}$ matrix, perform its singular value
decomposition, and compute the ratio $\sigma_2/\sigma_1$ of its two largest
singular values, which vanishes for an exactly separable solution.
The channel vector $v$ extracted from the decomposition is expected to satisfy
$\calA(\omega)v=Av$.
The separation constant is thus obtained as $A=v^{T}\calA(\omega)v/v^{T}v$.
The label $l$ is determined from the position of~$A$ among the eigenvalues of
$\calA(\omega)$, ordered by their real parts.
\end{enumerate}
We call an eigenvalue a candidate if $\re\omega>0$, $\im\omega<0$,
$\varrho<10^{-8}$, both decay margins exceed $3^\circ$,
$\sigma_2/\sigma_1<10^{-6}$, and $\|\calA v-Av\|<10^{-6}\|v\|$.
These single-calculation criteria are necessary but not sufficient.
In particular, the continuum solutions are separable as well, and
discretized continuum eigenvalues close to the lines~\eqref{eq:continua} pass
the criteria.
The decisive criterion is the stability under a change of the contour:
continuum eigenvalues move with the rotation angle, whereas QNMs stay in
place.
We accept a candidate as a QNM if it reappears, within a tolerance
$10^{-5}\max(1,|M\omega|)$, in calculations with different rotation angles.
This criterion identifies QNMs but does not measure their accuracy: the
truncation of the angular basis and of the Gaussian basis affects the
calculations at all rotation angles alike, so that a stable eigenvalue can
still have a sizable truncation error.
The dependence on~$\jmax$ and on the basis is therefore examined separately
(Sect.~\ref{sec:convergence}).
With $\theta>0$, only modes with $\re\omega>0$ are exposed; the modes with
$\re\omega<0$ are obtained from the calculation with $m\to-m$
(Sect.~\ref{sec:review}).

\section{Results}
\label{sec:results}

Unless stated otherwise, the results in this section are obtained by the
uniform scaling~\eqref{eq:uniform} with the basis~\eqref{eq:default-basis} and
$\varepsilon=10^{-10}$.
The reference values are obtained by the spectral
variant~\cite{Cook:2014cta} of Leaver's method~\cite{Leaver:1985ax}, which is
also used in the package \texttt{qnm}~\cite{Stein:2019mop}: the radial
equation is solved by Leaver's continued fraction, and the separation constant
is the eigenvalue of the matrix $\calA(\omega)$ of Eq.~\eqref{eq:B-matrix},
truncated at $j=\max(l,|m|,|s|)+30$ so that its truncation error is
negligible~\cite{Hughes:1999bq,Cook:2014cta}.
Note that this truncation is independent of~$\jmax$ of the coupled-channel
problem; the effect of~$\jmax$ on the CSM results is examined in
Sect.~\ref{sec:convergence}.
The reference frequencies agree with those of \texttt{qnm} to
$2\times10^{-12}M^{-1}$, and those for $s=-2$ agree with the data release of
Ref.~\cite{Motohashi:2024zenodo} to about $3\times10^{-15}M^{-1}$ at the spins
included there.
We write $\Delta\omega\equiv\vsup{\omega}{CSM}-\vsup{\omega}{Leaver}$.

\subsection{Schwarzschild limit}

Table~\ref{tab:schwarzschild} shows the fundamental modes for $a=0$.
The scalar and the gravitational frequencies agree with Leaver's method to
$2$--$4\times10^{-11}M^{-1}$.
Note that, for $s=-2$, the equation solved here is not the Regge--Wheeler equation used
in Ref.~\cite{Ogawa:2026veu} but the Liouville form of the Bardeen--Press
equation, with $V^{(1)}\neq0$ and complex potentials; the agreement therefore
tests the quadratic eigenvalue problem and the continuation of the potentials
to the contour.

\begin{table}[tb]
\centering
\caption{Schwarzschild limit $a=0$: fundamental ($n=0$) modes of the scalar ($s=0$) and gravitational ($s=-2$) perturbations obtained by the CSM (uniform, $\theta=60^\circ$, $m=0$, $\jmax=2$ for $s=0$, $\jmax=4$ for $s=-2$, default Gaussian basis) and by Leaver's method, with $\Delta\omega=\vsup{\omega}{CSM}-\vsup{\omega}{Leaver}$ in units of $M^{-1}$.}
\label{tab:schwarzschild}
\small
\setlength{\tabcolsep}{4pt}
\begin{tabular}{ccrrrrr}
\toprule
& & \multicolumn{2}{c}{CSM} & \multicolumn{2}{c}{Leaver} & \\
\cmidrule(lr){3-4}\cmidrule(lr){5-6}
$s$ & $l$ & $\re(M\omega)$ & $\im(M\omega)$ & $\re(M\omega)$ & $\im(M\omega)$ & $|\Delta\omega|$ \\
\midrule
$0$ & 1 & $0.2929361333$ & $-0.0976599889$ & $0.2929361333$ & $-0.0976599889$ & $3.7\times10^{-11}$ \\
$0$ & 2 & $0.4836438722$ & $-0.0967587760$ & $0.4836438722$ & $-0.0967587760$ & $3.3\times10^{-11}$ \\
\midrule
$-2$ & 2 & $0.3736716844$ & $-0.0889623157$ & $0.3736716844$ & $-0.0889623157$ & $3.3\times10^{-11}$ \\
$-2$ & 3 & $0.5994432884$ & $-0.0927030480$ & $0.5994432884$ & $-0.0927030479$ & $2.4\times10^{-11}$ \\
\bottomrule
\end{tabular}
\end{table}

\subsection{Spectrum of the complex-scaled problem for \texorpdfstring{$a=0.7M$}{a=0.7M}}

\begin{figure}[t]
\centering
\includegraphics[width=0.84\textwidth]{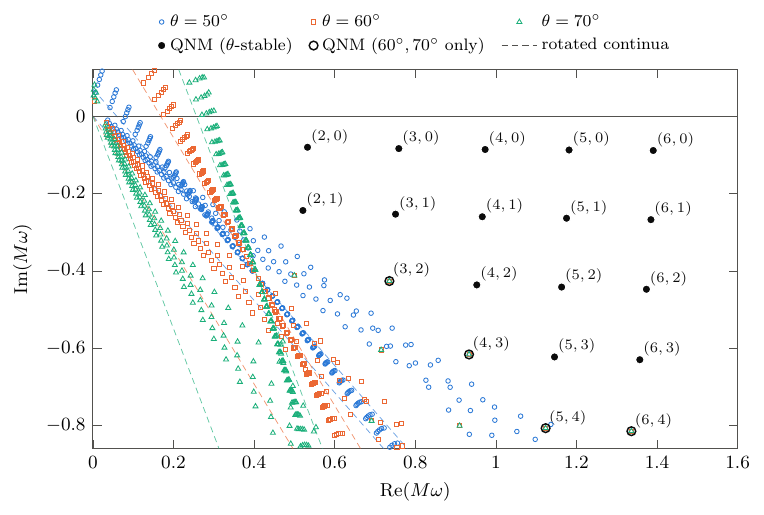}
\caption{Eigenvalues of the quadratic eigenvalue problem~\eqref{eq:qep} for
$a=0.7M$, $s=-2$, $m=2$, $\jmax=6$, and uniform scaling with three rotation
angles.
Dashed lines: the rotated continua~\eqref{eq:continua} for each angle.
Filled circles: eigenvalues that are stable under the three rotations, labeled
by $(l,n)$; open circles: eigenvalues that are stable for $60^\circ$ and
$70^\circ$ only.}
\label{fig:spectrum}
\end{figure}

Figure~\ref{fig:spectrum} shows the eigenvalues for $a=0.7M$, $s=-2$, $m=2$,
and $\jmax=6$ (five channels, $D=595$) at the rotation angles
$\theta=50^\circ$, $60^\circ$, and $70^\circ$.
Each calculation gives $2D=1190$ eigenvalues.
In the window shown, the eigenvalues other than the QNMs follow the two
rotated continua~\eqref{eq:continua}, which pass through the origin and
through the horizon threshold
$m\vsub{\Omega}{H}+\rmi s\kappa=(0.408-0.417\,\rmi)M^{-1}$, and turn with the
rotation angle.
The part of the horizon continuum above the threshold is the half with
$\re\omega<m\vsub{\Omega}{H}$, which contains the continuation of the
superradiant range (Sect.~\ref{sec:csm}).
About 170 to 220 eigenvalues per calculation pass the single-calculation
criteria of Sect.~\ref{sec:identification}; among them are discretized
continuum states near the horizon threshold, which are as separable as the
QNMs.
Fifteen eigenvalues are common to the three calculations within the
tolerance.
All of them are QNMs: they are listed in Table~\ref{tab:modes_a07}, and each
of them is a mode of Leaver's method with $l=2$, \dots, $6$ and $n\le3$, within
the differences given there.
Four more modes, $(l,n)=(3,2)$, $(4,3)$, $(5,4)$, and $(6,4)$, are stable
for $60^\circ$ and $70^\circ$ but are not yet converged at $50^\circ$; they are
marked by a dagger in Table~\ref{tab:modes_a07}.

\begin{table}[tb]
\centering
\caption{Quasinormal modes of the gravitational perturbations ($s=-2$, $m=2$) of the Kerr black hole with $a=0.7M$ obtained from the diagonalizations at $\theta=50^\circ$, $60^\circ$, and $70^\circ$ ($\jmax=6$, default Gaussian basis; see Fig.~\ref{fig:spectrum}). Listed are the frequencies at $\theta=60^\circ$, the largest deviation of the three values from their mean (spread), the difference $\Delta\omega=\vsup{\omega}{CSM}-\vsup{\omega}{Leaver}$ at $\theta=60^\circ$, in units of $M^{-1}$, and the separation constant obtained from the channel vector at $\theta=60^\circ$ with its difference $\Delta A_{lm}$ from Leaver's method. $\dagger$: stable for $\theta=60^\circ$ and $70^\circ$ only (spread of the two values). The errors for $l=5$ and $6$ are due to the angular truncation at $\jmax=6$ (see Table~\ref{tab:conv_jmax}).}
\label{tab:modes_a07}
\small
\setlength{\tabcolsep}{4pt}
\begin{tabular}{crrccrrc}
\toprule
& & & & & \multicolumn{3}{c}{$A_{lm}$} \\
\cmidrule(lr){6-8}
$(l,n)$ & $\re(M\omega)$ & $\im(M\omega)$ & spread & $|\Delta\omega|$ & $\re A_{lm}$ & $\im A_{lm}$ & $|\Delta A_{lm}|$ \\
\midrule
$(2,0)$ & $0.53260024$ & $-0.08079287$ & $8.6\times10^{-9}$ & $1.7\times10^{-10}$ & $2.90317$ & $0.18316$ & $3.7\times10^{-10}$ \\
$(2,1)$ & $0.52116077$ & $-0.24423832$ & $7.2\times10^{-7}$ & $5.1\times10^{-9}$ & $2.94979$ & $0.55128$ & $1.2\times10^{-8}$ \\
\midrule
$(3,0)$ & $0.75917472$ & $-0.08418965$ & $4.2\times10^{-9}$ & $4.3\times10^{-10}$ & $9.17735$ & $0.10434$ & $1.7\times10^{-8}$ \\
$(3,1)$ & $0.75104700$ & $-0.25377835$ & $4.2\times10^{-8}$ & $3.6\times10^{-9}$ & $9.19921$ & $0.31359$ & $2.0\times10^{-8}$ \\
$(3,2)$$^{\dagger}$ & $0.73579269$ & $-0.42677922$ & $1.9\times10^{-7}$ & $3.0\times10^{-8}$ & $9.24217$ & $0.52435$ & $7.5\times10^{-8}$ \\
\midrule
$(4,0)$ & $0.97338896$ & $-0.08654508$ & $4.7\times10^{-9}$ & $4.0\times10^{-7}$ & $17.29428$ & $0.07675$ & $1.7\times10^{-5}$ \\
$(4,1)$ & $0.96629413$ & $-0.26044511$ & $4.8\times10^{-8}$ & $4.7\times10^{-7}$ & $17.31017$ & $0.23047$ & $2.0\times10^{-5}$ \\
$(4,2)$ & $0.95263076$ & $-0.43668627$ & $2.6\times10^{-7}$ & $6.0\times10^{-7}$ & $17.34182$ & $0.38486$ & $2.6\times10^{-5}$ \\
$(4,3)$$^{\dagger}$ & $0.93339993$ & $-0.61653115$ & $7.1\times10^{-7}$ & $1.0\times10^{-6}$ & $17.38901$ & $0.54029$ & $3.9\times10^{-5}$ \\
\midrule
$(5,0)$ & $1.18165756$ & $-0.08788983$ & $4.1\times10^{-9}$ & $8.1\times10^{-5}$ & $27.31549$ & $0.06794$ & $4.3\times10^{-3}$ \\
$(5,1)$ & $1.17538113$ & $-0.26424421$ & $3.5\times10^{-8}$ & $8.7\times10^{-5}$ & $27.32953$ & $0.20404$ & $4.6\times10^{-3}$ \\
$(5,2)$ & $1.16314039$ & $-0.44228071$ & $1.5\times10^{-7}$ & $1.0\times10^{-4}$ & $27.35774$ & $0.34077$ & $5.3\times10^{-3}$ \\
$(5,3)$ & $1.14554242$ & $-0.62297778$ & $1.9\times10^{-6}$ & $1.2\times10^{-4}$ & $27.40035$ & $0.47857$ & $6.4\times10^{-3}$ \\
$(5,4)$$^{\dagger}$ & $1.12344614$ & $-0.80709360$ & $3.6\times10^{-6}$ & $1.5\times10^{-4}$ & $27.45769$ & $0.61788$ & $8.1\times10^{-3}$ \\
\midrule
$(6,0)$ & $1.39048516$ & $-0.08916800$ & $2.5\times10^{-9}$ & $3.8\times10^{-3}$ & $39.50317$ & $0.03904$ & $2.4\times10^{-1}$ \\
$(6,1)$ & $1.38477683$ & $-0.26793806$ & $3.0\times10^{-8}$ & $3.9\times10^{-3}$ & $39.50903$ & $0.11717$ & $2.5\times10^{-1}$ \\
$(6,2)$ & $1.37355600$ & $-0.44798808$ & $2.4\times10^{-7}$ & $4.1\times10^{-3}$ & $39.52068$ & $0.19547$ & $2.6\times10^{-1}$ \\
$(6,3)$ & $1.35720769$ & $-0.63009554$ & $1.8\times10^{-6}$ & $4.4\times10^{-3}$ & $39.53802$ & $0.27407$ & $2.8\times10^{-1}$ \\
$(6,4)$$^{\dagger}$ & $1.33628939$ & $-0.81492099$ & $6.2\times10^{-6}$ & $4.9\times10^{-3}$ & $39.56088$ & $0.35309$ & $3.0\times10^{-1}$ \\
\bottomrule
\end{tabular}
\end{table}

For the modes with $l\le4$, the values at $\theta=60^\circ$ agree with
Leaver's method to between $2\times10^{-10}$ and $10^{-6}$.
The larger errors for $l=5$ and $6$, of order $10^{-4}$ and $4$--$5\times10^{-3}$,
are not visible in the stability with respect to~$\theta$, which is better
than $2\times10^{-6}$ for the fifteen modes that are stable under all three
rotations and better than $7\times10^{-6}$ for the other four: they are due to
the truncation of the angular basis, which is the same at all rotation angles
and is discussed below.
The fifteen stable eigenvalues are thus all QNMs, but only those with
$l\le4$ are accurate frequencies at $\jmax=6$.
For the modes $(2,0)$ and $(3,0)$ at $\theta=60^\circ$, the backward errors
are $5\times10^{-16}$ and $6\times10^{-16}$, the separability ratios
$\sigma_2/\sigma_1$ are $5\times10^{-14}$ and $2\times10^{-14}$, and the
separation constants read off from the eigenvectors,
$A=2.903167+0.183158\,\rmi$ and $9.177345+0.104345\,\rmi$, differ from those
of Leaver's method by $4\times10^{-10}$ and $2\times10^{-8}$.
The separation constants of all modes are listed in
Table~\ref{tab:modes_a07}; like the frequencies, they are affected by the
angular truncation for $l$ close to~$\jmax$, and more strongly so.

The eigenvalues with $\re\omega<0$ lie outside the window of
Fig.~\ref{fig:spectrum}.
In Eq.~\eqref{eq:V-matrices}, $V^{(0)}$ and $V^{(2)}$ are even and $V^{(1)}$
is odd under $(s,m)\to(-s,-m)$; that is,
Eq.~\eqref{eq:coupled-schrodinger} is invariant under
$(s,m,\omega)\to(-s,-m,-\omega)$, which reflects the symmetry
$(t,\varphi)\to(-t,-\varphi)$ of the Kerr geometry.
The eigenvalues with $\re\omega<0$ are therefore those of the problem with
$-s$ and $-m$ with the opposite sign.
Besides discretized continuum eigenvalues, which belong to the halves of the
two continua with $\rho<0$, the three calculations have fifteen eigenvalues
with $\re\omega<0$ in common within the tolerance, all with $\im\omega>0$:
these are $-\omega_{l,-m,n}$ with $l=2$, \dots, $6$ and $n\le l-2$, where
$\omega_{l,-m,n}$ are the QNM frequencies for the azimuthal number $-m$,
which do not depend on the sign of~$s$~\cite{Teukolsky:1974yv}.
For $l\le4$, the values at $\theta=60^\circ$ agree with those of Leaver's
method for $-m$ to $2\times10^{-7}$ or better, and to better than $10^{-10}$
for $(l,n)=(2,0)$ and $(3,0)$; for $l=5$ and $6$, the differences are of order
$5\times10^{-5}$ and $3\times10^{-3}$, as expected from the angular
truncation.
The corresponding eigenfunctions are ingoing at infinity and outgoing at the
horizon; that is, they are the time reverses of QNMs, not unstable modes.
Note that the complex conjugates of these eigenvalues are the QNM
frequencies of the present problem with $\re\omega<0$
(Sect.~\ref{sec:review}).
Thus, although these QNMs are not exposed for $\theta>0$, one diagonalization
contains the QNM frequencies for both signs of~$m$.

\subsection{Convergence}
\label{sec:convergence}

Table~\ref{tab:conv_jmax} shows the dependence on the angular truncation.
A mode with multipole number $l$ requires channels up to about
$\jmax=l+3$ or $l+4$ at this spin: the error of the $(4,0)$ mode decreases
from $3\times10^{-3}$ at $\jmax=4$ to $1.4\times10^{-10}$ at $\jmax=8$, and
those of the $l=2$ modes are saturated at $\jmax=5$.
The saturation values, $1$--$2\times10^{-10}$ for the fundamental modes and
$5\times10^{-9}$ for the first overtone, are set by the radial basis and the
rotation angle.
The cost grows as $D^3$, with $D$ proportional to the number of channels.

\begin{table}[tb]
\centering
\caption{Convergence in the angular truncation $\jmax$ for $a=0.7M$, $s=-2$, $m=2$ (uniform CSM, $\theta=60^\circ$, default Gaussian basis). $\Delta\omega=\vsup{\omega}{CSM}-\vsup{\omega}{Leaver}$ in units of $M^{-1}$; $D$ is the dimension of the quadratic eigenvalue problem (angular channels $j=2$, \dots, $\jmax$).}
\label{tab:conv_jmax}
\small
\setlength{\tabcolsep}{3.5pt}
\begin{tabular}{crrrrrrr}
\toprule
& \multicolumn{2}{c}{Leaver} & \multicolumn{5}{c}{$|\Delta\omega|$ (CSM)} \\
\cmidrule(lr){2-3}\cmidrule(lr){4-8}
$(l,n)$ & $\re(M\omega)$ & $\im(M\omega)$ & $\jmax=4$ & $\jmax=5$ & $\jmax=6$ & $\jmax=7$ & $\jmax=8$ \\
$D$ & & & 357 & 476 & 595 & 714 & 833 \\
\midrule
$(2,0)$ & $0.53260024$ & $-0.08079287$ & $2.8\times10^{-8}$ & $1.6\times10^{-10}$ & $1.7\times10^{-10}$ & $1.7\times10^{-10}$ & $1.7\times10^{-10}$ \\
$(2,1)$ & $0.52116077$ & $-0.24423832$ & $4.6\times10^{-8}$ & $5.1\times10^{-9}$ & $5.1\times10^{-9}$ & $5.1\times10^{-9}$ & $5.1\times10^{-9}$ \\
$(3,0)$ & $0.75917472$ & $-0.08418965$ & $3.3\times10^{-5}$ & $1.7\times10^{-7}$ & $4.3\times10^{-10}$ & $1.2\times10^{-10}$ & $1.2\times10^{-10}$ \\
$(4,0)$ & $0.97338862$ & $-0.08654488$ & $3.3\times10^{-3}$ & $5.7\times10^{-5}$ & $4.0\times10^{-7}$ & $1.6\times10^{-9}$ & $1.4\times10^{-10}$ \\
\bottomrule
\end{tabular}
\end{table}

The angular truncation error is that of the spectral method for the angular
equation alone.
Since the radial operator in Eq.~\eqref{eq:radial-coupled} is the same in all
channels, the coupled system truncated at~$\jmax$ separates exactly:
its solutions are $R_j=v_jR$, where $v$ is an eigenvector of the truncated
matrix $\calA(\omega)$ of Eq.~\eqref{eq:B-matrix}, $j\le\jmax$, and $R$ obeys
the radial equation~\eqref{eq:radial} with $A$ replaced by the corresponding
eigenvalue, which we denote by~$A^{(\jmax)}$.
The CSM frequency at a given $\jmax$ is therefore, up to the error of the
radial basis, the QNM frequency of the separated equations with this truncated
separation constant.
In fact, the difference between the two, which we compute as the reference
values but with $\calA(\omega)$ truncated at~$\jmax$, does not depend
on~$\jmax$ and equals the saturation value of Table~\ref{tab:conv_jmax} for each
mode.
Thus, the truncation affects the frequency only through the separation
constant; to first order, the frequency is shifted by
$(\partial\omega/\partial A)(A^{(\jmax)}-A)$, where
$\partial\omega/\partial A$ is the response of the QNM frequency when the
separation constant $A(\omega)$ in Eq.~\eqref{eq:radial} is shifted by a
constant.

The shift of the separation constant is of second order in the omitted
components of the eigenvector.
Let $v$ now denote the eigenvector of the untruncated matrix,
$\calA(\omega)v=Av$, normalized as $v^{T}v=1$; its components are the
expansion coefficients of the spheroidal harmonic in the basis $\sY{j}{m}$
(Sect.~\ref{sec:coupled}).
Since $\calA(\omega)$ is complex symmetric, we have
\begin{align}
\frac{\tilde v^{T}\calA\,\tilde v}{\tilde v^{T}\tilde v}
=A+\frac{(\tilde v-v)^{T}(\calA-A)(\tilde v-v)}{\tilde v^{T}\tilde v}
\label{eq:rayleigh}
\end{align}
for any vector $\tilde v$; that is, the eigenvalue is stationary with respect
to the eigenvector.
The truncation restricts $\tilde v$ to vectors with $\tilde v_j=0$ for
$j>\jmax$.
For such a vector, $\tilde v-v$ contains the omitted components of~$v$, the
largest of which is $v_{\jmax+1}$, and to leading order we obtain
\begin{align}
A^{(\jmax)}-A\simeq\left(\Lambda_{\jmax+1}-\Lambda_l\right)v_{\jmax+1}^2 .
\label{eq:dA-truncation}
\end{align}
For the entries of Table~\ref{tab:conv_jmax} above the saturation values,
Eq.~\eqref{eq:dA-truncation} reproduces the shift of the eigenvalue of
$\calA(\omega)$ within $4\%$.
The error of the frequency is thus of the order of $|v_{\jmax+1}|^2$, the
square of the first omitted coefficient: for these entries, the ratio
$M|\Delta\omega|/|v_{\jmax+1}|^2$ lies between $0.2$ and $1.2$, which is the
product of $M|\partial\omega/\partial A|\simeq0.02$--$0.04$ and
$\Lambda_{\jmax+1}-\Lambda_l$.

The coefficients $v_j$ decrease rapidly with the distance of~$j$ from $l$.
For $a=0$, $v_j=\delta_{jl}$.
For $a\neq0$, the row $j=l+1$ of $\calA(\omega)v=Av$ gives, to first order in
the couplings,
\begin{align}
\frac{v_{l+1}}{v_l}\simeq\frac{\calA_{l+1,l}}{A-\calA_{l+1,l+1}},\qquad
\calA_{l+1,l}=2as\omega\,C^{(1)}_{l+1,l}-a^2\omega^2C^{(2)}_{l+1,l}.
\label{eq:v-ratio}
\end{align}
Here, $v_l\simeq1$ because, under the normalization $v^Tv=1$,
the deviation of~$v_l$ from unity is of second order
in the couplings.
For $j\ge l+2$, the row $j$ gives
$v_j\simeq(\calA_{j,j-1}v_{j-1}+\calA_{j,j-2}v_{j-2})/(A-\calA_{jj})$, where
the second coupling comes from $C^{(2)}$.
The denominators grow as $\Lambda_j-\Lambda_l=(j-l)(j+l+1)$.
For the $(2,0)$ mode at $a=0.7M$, with $a\omega\simeq0.37$,
Eq.~\eqref{eq:v-ratio} gives $|v_3|\simeq0.07$, and the coefficients are
$|v_j|=7\times10^{-2}$, $4\times10^{-3}$, $2\times10^{-4}$, and
$6\times10^{-6}$ for $j=3$, \dots, $6$; for the $(4,0)$ mode, with
$a\omega\simeq0.68$, they are $0.12$, $1.1\times10^{-2}$, $7\times10^{-4}$,
and $4\times10^{-5}$ for $j=5$, \dots, $8$.
Thus, the required $\jmax-l$ grows with $|a\omega|$, that is, with the spin,
the multipole number, and the overtone number, and with $|s|$, since the
coupling of first order in $a\omega$ is proportional to~$s$.
It does not depend on the rotation angle or on the radial basis, which do not
enter $\calA(\omega)$.

The dependence on the radial basis is shown in Table~\ref{tab:conv_basis}.
\begin{table}[tb]
\centering
\caption{Dependence on the radial Gaussian basis for $a=0.7M$, $s=-2$, $m=2$, $\jmax=6$ (uniform CSM, $\theta=60^\circ$): $|\vsup{\omega}{CSM}-\vsup{\omega}{Leaver}|$ in units of $M^{-1}$ for $(l,n)=(2,0)$ and $(2,1)$. $N_b$ ranges $b_i$ between $\vsub{b}{min}=0.5M$ and $\vsub{b}{max}$ in geometric progression, centers $d=k\,b_i$ with $k\in\mathcal{K}$, complex ranges $\nu=(1\pm\rmi\xi)/b_i^2$ ($\xi=0$: real ranges); kept/raw is the number of radial functions per channel retained after the Gram cutoff. The default basis is marked with $\ast$; the last two rows change only its Gram cutoff.}
\label{tab:conv_basis}
\small
\setlength{\tabcolsep}{4pt}
\begin{tabular}{rcrrrrrr}
\toprule
& & & & & & \multicolumn{2}{c}{$|\Delta\omega|$} \\
\cmidrule(lr){7-8}
$N_b$ & $\mathcal{K}$ & $\xi$ & $\vsub{b}{max}/M$ & cutoff & kept/raw & $(2,0)$ & $(2,1)$ \\
\midrule
12 & $\{0,\pm1\}$ & 0 & 30 & $10^{-10}$ & 36/36 & $1.4\times10^{-3}$ & $3.0\times10^{-2}$ \\
12 & $\{0,\pm1,\pm2\}$ & 0 & 30 & $10^{-10}$ & 52/60 & $7.4\times10^{-5}$ & $5.2\times10^{-4}$ \\
12 & $\{0,\pm1\}$ & 1 & 40 & $10^{-10}$ & 70/72 & $4.5\times10^{-4}$ & $5.5\times10^{-3}$ \\
12 & $\{0,\pm1,\pm2\}$ & 1 & 40 & $10^{-10}$ & 104/120 & $2.4\times10^{-7}$ & $3.5\times10^{-6}$ \\
16$^\ast$ & $\{0,\pm1,\pm2\}$ & 1 & 40 & $10^{-10}$ & 119/160 & $1.7\times10^{-10}$ & $5.1\times10^{-9}$ \\
20 & $\{0,\pm1,\pm2\}$ & 1 & 60 & $10^{-10}$ & 131/200 & $4.1\times10^{-10}$ & $5.2\times10^{-9}$ \\
\midrule
16 & $\{0,\pm1,\pm2\}$ & 1 & 40 & $10^{-8}$ & 100/160 & $1.7\times10^{-8}$ & $1.2\times10^{-6}$ \\
16 & $\{0,\pm1,\pm2\}$ & 1 & 40 & $10^{-12}$ & 133/160 & $1.4\times10^{-10}$ & $3.6\times10^{-9}$ \\
\bottomrule
\end{tabular}
\end{table}

A small real-range basis with centers $\mathcal{K}=\{0,\pm1\}$ reproduces the
fundamental mode only to $10^{-3}$.
Both the wider set of centers and the complex ranges are needed: either of
them alone gives $10^{-4}$, and together they give $2\times10^{-7}$ with 104
functions and $2\times10^{-10}$ with the 119 functions of the
basis~\eqref{eq:default-basis}.
A further enlargement of the basis does not improve the result.
The result depends on the cutoff of the Gram matrix: $\varepsilon=10^{-8}$ removes useful
functions and degrades the fundamental mode to $2\times10^{-8}$, whereas
$\varepsilon=10^{-12}$ changes little.
The quadrature is not a limiting factor: halving the width of the panels,
using 12-point Gauss--Legendre rules, or enlarging the integration range
changes the frequencies of the $(l,m,n)=(2,2,0)$, $(3,2,0)$, and $(2,2,1)$ modes by
less than $10^{-14}M^{-1}$ (Table~\ref{tab:excitation_conv} in Sect.~\ref{sec:eigenvectors}).

\subsection{Comparison with Leaver's method for varying spin}
\label{sec:spin-scan}

Table~\ref{tab:spin_scan} shows the fundamental modes with $l=2$ and $3$,
$m=2$, as functions of the spin, with $\jmax=6$ for $a/M\le0.8$ and $\jmax=7$
above, since the required number of channels grows with $|a\omega|$
(Sect.~\ref{sec:convergence}); for the $(2,0)$ mode, $a\omega\simeq0.37$ at
$a/M=0.7$ and $0.86$ at $a/M=0.99$.
For $a/M\le0.6$, the differences from Leaver's method are below $10^{-10}$.
They increase with the spin, to $2\times10^{-9}$ at $a/M=0.9$ and
$4\times10^{-8}$ at $a/M=0.99$ for the $(2,0)$ mode.
The increase of the $(3,0)$ error toward $a/M=0.8$ is due to the angular
truncation at $\jmax=6$, which limits this mode already at $a/M=0.7$
(Table~\ref{tab:conv_jmax}): with $\jmax=7$, the error at $a/M=0.8$ is
$2\times10^{-10}$ instead of $2\times10^{-9}$, and at $a/M=0.9$ it is
$6\times10^{-10}$.
Note that we use the same basis and rotation angle for all spins.
We have not examined whether adapting them reduces the error of the $(2,0)$
mode near extremality, where its frequency approaches $m\vsub{\Omega}{H}$ and
$\kappa\to0$~\cite{Detweiler:1980gk,Hod:2008zz,Yang:2012pj}.

\begin{table}[tb]
\centering
\caption{Spin dependence for $s=-2$, $m=2$: QNM frequencies $M\omega$ obtained by the CSM (uniform, $\theta=60^\circ$, default Gaussian basis, $\jmax=6$ for $a/M\le0.8$ and $\jmax=7$ above) and their difference $\Delta\omega=\vsup{\omega}{CSM}-\vsup{\omega}{Leaver}$ from Leaver's method, in units of $M^{-1}$.}
\label{tab:spin_scan}
\small
\setlength{\tabcolsep}{4pt}
\begin{tabular}{rcrrrrrr}
\toprule
 & & \multicolumn{3}{c}{$(l,n)=(2,0)$} & \multicolumn{3}{c}{$(l,n)=(3,0)$} \\
\cmidrule(lr){3-5}\cmidrule(lr){6-8}
$a/M$ & $\jmax$ & $\re(M\omega)$ & $\im(M\omega)$ & $|\Delta\omega|$ & $\re(M\omega)$ & $\im(M\omega)$ & $|\Delta\omega|$ \\
\midrule
0.0 & 6 & $0.37367168$ & $-0.08896232$ & $3.3\times10^{-11}$ & $0.59944329$ & $-0.09270305$ & $2.4\times10^{-11}$ \\
0.1 & 6 & $0.38701754$ & $-0.08870570$ & $3.8\times10^{-11}$ & $0.61370002$ & $-0.09249953$ & $2.6\times10^{-11}$ \\
0.2 & 6 & $0.40214532$ & $-0.08831117$ & $4.4\times10^{-11}$ & $0.62973850$ & $-0.09212426$ & $2.7\times10^{-11}$ \\
0.3 & 6 & $0.41952668$ & $-0.08772927$ & $5.2\times10^{-11}$ & $0.64795808$ & $-0.09152479$ & $2.9\times10^{-11}$ \\
0.4 & 6 & $0.43984192$ & $-0.08688196$ & $6.5\times10^{-11}$ & $0.66891851$ & $-0.09062029$ & $3.1\times10^{-11}$ \\
0.5 & 6 & $0.46412303$ & $-0.08563883$ & $8.0\times10^{-11}$ & $0.69344039$ & $-0.08928035$ & $3.0\times10^{-11}$ \\
0.6 & 6 & $0.49404478$ & $-0.08376520$ & $9.7\times10^{-11}$ & $0.72280197$ & $-0.08727996$ & $5.9\times10^{-11}$ \\
0.7 & 6 & $0.53260024$ & $-0.08079287$ & $1.7\times10^{-10}$ & $0.75917472$ & $-0.08418965$ & $4.3\times10^{-10}$ \\
0.8 & 6 & $0.58601697$ & $-0.07562955$ & $4.2\times10^{-10}$ & $0.80678275$ & $-0.07904586$ & $2.3\times10^{-9}$ \\
0.9 & 7 & $0.67161427$ & $-0.06486924$ & $1.6\times10^{-9}$ & $0.87618282$ & $-0.06890473$ & $5.7\times10^{-10}$ \\
0.95 & 7 & $0.74632000$ & $-0.05314901$ & $4.6\times10^{-9}$ & $0.92937474$ & $-0.05826751$ & $1.0\times10^{-9}$ \\
0.99 & 7 & $0.87089267$ & $-0.02939039$ & $3.8\times10^{-8}$ & $0.99914036$ & $-0.03712977$ & $1.2\times10^{-9}$ \\
\bottomrule
\end{tabular}
\end{table}

Tables~\ref{tab:leaver_csm_m0} and~\ref{tab:leaver_csm_m1} list the $l=2$
fundamental modes with $m=0$ and $m=\pm1$ for the spins tabulated by
Leaver~\cite{Leaver:1985ax}.
Following that reference, these two tables use units $2M=1$, in which
$a\le1/2$ and the entries are $2M\omega$; the rows with $\re\omega<0$ are
obtained from the calculation with $m\to-m$.
For all 32 entries the two methods agree to
$|\Delta\omega|\le2.1\times10^{-10}$, including the nearly extremal case
$a=0.4999$, that is, $a/M=0.9998$, and the separation constants agree to the
digits shown.


\begin{table}[tb]
\centering
\caption{Kerr, $l=2$, $m=0$ fundamental mode ($s=-2$) by Leaver's method~\cite{Leaver:1985ax} and by the CSM, in units $2M=1$. Leaver: continued fraction truncated at 8000 terms. CSM: uniform complex scaling with $\theta=60^\circ$ and $\jmax=6$ for $a\le0.4$ and $\jmax=7$ for $a\ge0.45$. $\Delta\omega_1=\vsup{\omega}{CSM}_1-\vsup{\omega}{Leaver}_1$. The separation constant $A_{lm}$ is Leaver's; the CSM value agrees with it to the digits shown. The rows with $\re(\omega_1)<0$ follow from the computation with $m\to-m$ through $\omega_1\to-\omega_1^*$, $A_{lm}\to A_{lm}^*$.}
\label{tab:leaver_csm_m0}
\small
\setlength{\tabcolsep}{3pt}
\begin{tabular}{rrrrrrrr}
\toprule
 & & & \multicolumn{2}{c}{Leaver} & \multicolumn{2}{c}{CSM} & \\
\cmidrule(lr){4-5}\cmidrule(lr){6-7}
$a$ & $\re(A_{lm})$ & $\im(A_{lm})$ & $\re(\omega_1)$ & $\im(\omega_1)$ & $\re(\omega_1)$ & $\im(\omega_1)$ & $|\Delta\omega_1|$ \\
\midrule
0.0000 & $4.000000$ & $0.000000$ & $0.74734337$ & $-0.17792463$ & $0.74734337$ & $-0.17792463$ & $6.7\times10^{-11}$ \\
0.1000 & $3.997216$ & $0.001395$ & $0.75024789$ & $-0.17740081$ & $0.75024789$ & $-0.17740081$ & $6.5\times10^{-11}$ \\
0.2000 & $3.988560$ & $0.005596$ & $0.75936317$ & $-0.17565311$ & $0.75936317$ & $-0.17565311$ & $6.0\times10^{-11}$ \\
0.3000 & $3.972969$ & $0.012620$ & $0.77610784$ & $-0.17198934$ & $0.77610784$ & $-0.17198934$ & $5.6\times10^{-11}$ \\
0.4000 & $3.947997$ & $0.022256$ & $0.80383470$ & $-0.16431253$ & $0.80383470$ & $-0.16431253$ & $5.3\times10^{-11}$ \\
0.4500 & $3.930384$ & $0.027633$ & $0.82400893$ & $-0.15696539$ & $0.82400893$ & $-0.15696539$ & $5.4\times10^{-11}$ \\
0.4900 & $3.912688$ & $0.031516$ & $0.84450849$ & $-0.14706481$ & $0.84450849$ & $-0.14706481$ & $5.4\times10^{-11}$ \\
0.4999 & $3.907695$ & $0.032274$ & $0.85023124$ & $-0.14364946$ & $0.85023124$ & $-0.14364946$ & $5.4\times10^{-11}$ \\
\midrule
0.0000 & $4.000000$ & $0.000000$ & $-0.74734337$ & $-0.17792463$ & $-0.74734337$ & $-0.17792463$ & $6.7\times10^{-11}$ \\
0.1000 & $3.997216$ & $-0.001395$ & $-0.75024789$ & $-0.17740081$ & $-0.75024789$ & $-0.17740081$ & $6.5\times10^{-11}$ \\
0.2000 & $3.988560$ & $-0.005596$ & $-0.75936317$ & $-0.17565311$ & $-0.75936317$ & $-0.17565311$ & $6.0\times10^{-11}$ \\
0.3000 & $3.972969$ & $-0.012620$ & $-0.77610784$ & $-0.17198934$ & $-0.77610784$ & $-0.17198934$ & $5.6\times10^{-11}$ \\
0.4000 & $3.947997$ & $-0.022256$ & $-0.80383470$ & $-0.16431253$ & $-0.80383470$ & $-0.16431253$ & $5.3\times10^{-11}$ \\
0.4500 & $3.930384$ & $-0.027633$ & $-0.82400893$ & $-0.15696539$ & $-0.82400893$ & $-0.15696539$ & $5.4\times10^{-11}$ \\
0.4900 & $3.912688$ & $-0.031516$ & $-0.84450849$ & $-0.14706481$ & $-0.84450849$ & $-0.14706481$ & $5.4\times10^{-11}$ \\
0.4999 & $3.907695$ & $-0.032274$ & $-0.85023124$ & $-0.14364946$ & $-0.85023124$ & $-0.14364946$ & $5.4\times10^{-11}$ \\
\bottomrule
\end{tabular}
\end{table}

\begin{table}[tb]
\centering
\caption{Same as Table~\ref{tab:leaver_csm_m0}, but for the $l=2$, $m=1$ fundamental mode.}
\label{tab:leaver_csm_m1}
\small
\setlength{\tabcolsep}{3pt}
\begin{tabular}{rrrrrrrr}
\toprule
 & & & \multicolumn{2}{c}{Leaver} & \multicolumn{2}{c}{CSM} & \\
\cmidrule(lr){4-5}\cmidrule(lr){6-7}
$a$ & $\re(A_{lm})$ & $\im(A_{lm})$ & $\re(\omega_1)$ & $\im(\omega_1)$ & $\re(\omega_1)$ & $\im(\omega_1)$ & $|\Delta\omega_1|$ \\
\midrule
0.0000 & $4.000000$ & $0.000000$ & $0.74734337$ & $-0.17792463$ & $0.74734337$ & $-0.17792463$ & $6.7\times10^{-11}$ \\
0.1000 & $3.893152$ & $0.025197$ & $0.77649564$ & $-0.17697704$ & $0.77649564$ & $-0.17697704$ & $7.4\times10^{-11}$ \\
0.2000 & $3.767574$ & $0.053241$ & $0.81595822$ & $-0.17451429$ & $0.81595822$ & $-0.17451429$ & $8.0\times10^{-11}$ \\
0.3000 & $3.612473$ & $0.083470$ & $0.87193694$ & $-0.16912836$ & $0.87193694$ & $-0.16912836$ & $9.9\times10^{-11}$ \\
0.4000 & $3.402282$ & $0.112173$ & $0.96046141$ & $-0.15590996$ & $0.96046141$ & $-0.15590996$ & $1.5\times10^{-10}$ \\
0.4500 & $3.253446$ & $0.119510$ & $1.03258281$ & $-0.13960869$ & $1.03258281$ & $-0.13960869$ & $1.9\times10^{-10}$ \\
0.4900 & $3.079660$ & $0.102157$ & $1.12831016$ & $-0.10328544$ & $1.12831016$ & $-0.10328544$ & $2.1\times10^{-10}$ \\
0.4999 & $3.021313$ & $0.079036$ & $1.16254608$ & $-0.07688388$ & $1.16254608$ & $-0.07688388$ & $1.6\times10^{-10}$ \\
\midrule
0.0000 & $4.000000$ & $0.000000$ & $-0.74734337$ & $-0.17792463$ & $-0.74734337$ & $-0.17792463$ & $6.7\times10^{-11}$ \\
0.1000 & $4.093892$ & $0.022240$ & $-0.72547671$ & $-0.17787089$ & $-0.72547671$ & $-0.17787089$ & $5.5\times10^{-11}$ \\
0.2000 & $4.178362$ & $0.041496$ & $-0.70926517$ & $-0.17696801$ & $-0.70926517$ & $-0.17696801$ & $4.3\times10^{-11}$ \\
0.3000 & $4.255785$ & $0.057669$ & $-0.69782136$ & $-0.17513239$ & $-0.69782136$ & $-0.17513239$ & $3.0\times10^{-11}$ \\
0.4000 & $4.327863$ & $0.070489$ & $-0.69071157$ & $-0.17200693$ & $-0.69071157$ & $-0.17200693$ & $2.2\times10^{-11}$ \\
0.4500 & $4.362295$ & $0.075474$ & $-0.68871743$ & $-0.16972992$ & $-0.68871743$ & $-0.16972992$ & $2.1\times10^{-11}$ \\
0.4900 & $4.389168$ & $0.078676$ & $-0.68784485$ & $-0.16742525$ & $-0.68784485$ & $-0.16742525$ & $2.2\times10^{-11}$ \\
0.4999 & $4.395731$ & $0.079351$ & $-0.68772415$ & $-0.16677493$ & $-0.68772415$ & $-0.16677493$ & $2.3\times10^{-11}$ \\
\bottomrule
\end{tabular}
\end{table}

Near extremality, the reference values require some care: Leaver's method
determines each frequency by an iteration from an initial guess, which we
obtain by following the mode from $a=0$ in small steps of~$a$, and since the
QNM frequencies approach each other for $a\to M$~\cite{Yang:2012pj,Yang:2013uba},
the steps had to be reduced to $0.005M$ and the continued fraction extended to
8000 terms.
The CSM gives all eigenvalues of the pencil at once, without initial guesses;
the labeling of its eigenvalues, on the other hand, relies on the separation
constant and on the comparison between different rotation angles.

\subsection{Scalar and electromagnetic perturbations}
\label{sec:spins}

The formulation holds for any spin weight, which enters through
$\Lambda_j$, the coupling coefficients~\eqref{eq:alpha-beta}, and the radial
functions $f_0$ and $f_1$.
Table~\ref{tab:spins} shows the fundamental modes with $l=1$, $2$, $3$ and
$m=1$ of the scalar ($s=0$) and the electromagnetic ($s=-1$) field for
$a=0.7M$, obtained with the same basis and rotation angle as before.
They agree with Leaver's method to $2\times10^{-10}M^{-1}$ or better.

\begin{table}[tb]
\centering
\caption{Scalar ($s=0$) and electromagnetic ($s=-1$) QNMs for $a=0.7M$, $m=1$: frequencies $M\omega$ and separation constants $A_{lm}$ by Leaver's method, and the difference $\Delta\omega=\vsup{\omega}{CSM}-\vsup{\omega}{Leaver}$ of the CSM (uniform scaling, $\theta=60^\circ$, $\jmax=6$, default Gaussian basis), in units of $M^{-1}$.}
\label{tab:spins}
\small
\setlength{\tabcolsep}{4pt}
\begin{tabular}{ccrrrrr}
\toprule
$s$ & $(l,m,n)$ & $\re(M\omega)$ & $\im(M\omega)$ & $\re A_{lm}$ & $\im A_{lm}$ & $|\Delta\omega|$ \\
\midrule
$0$ & $(1,1,0)$ & $0.37915853$ & $-0.08884819$ & $1.986670$ & $0.006623$ & $2.9\times10^{-11}$ \\
 & $(2,1,0)$ & $0.56923732$ & $-0.08948423$ & $5.933551$ & $0.021454$ & $3.1\times10^{-11}$ \\
 & $(3,1,0)$ & $0.76504837$ & $-0.09001217$ & $11.868120$ & $0.031440$ & $7.7\times10^{-11}$ \\
\addlinespace
$-1$ & $(1,1,0)$ & $0.32665536$ & $-0.08186896$ & $1.743647$ & $0.072406$ & $5.7\times10^{-11}$ \\
 & $(2,1,0)$ & $0.54143890$ & $-0.08752754$ & $5.824667$ & $0.036265$ & $4.6\times10^{-11}$ \\
 & $(3,1,0)$ & $0.74600684$ & $-0.08909765$ & $11.805235$ & $0.036177$ & $1.7\times10^{-10}$ \\
\bottomrule
\end{tabular}
\end{table}

\subsection{Overtones and the rotation angle}
\label{sec:overtones}

Table~\ref{tab:overtones} shows the overtones of the $(l,m)=(2,2)$ mode for
$a=0.7M$ at four rotation angles.
The smallest angle at which a mode satisfies both
conditions~\eqref{eq:decay-conditions} is
$\vsub{\theta}{min}=\max(-\arg\omega,-\arg\kH)$.
For $n\le2$, it is set by the condition at infinity.
For $n=3$, the condition at the horizon is the stronger one,
$\vsub{\theta}{min}=69.4^\circ$ instead of $51.1^\circ$, because
$\im\kH=\im\omega+2\kappa$ has become negative while $\re\kH$ is small.
Being exposed is not sufficient for accuracy.
With the present basis, the error decreases rapidly with the angular distance
$\theta-\vsub{\theta}{min}$ of the mode from the rotated continuum: for the $n=2$
mode it is $10^{-2}$ at a distance of $10^\circ$ ($\theta=50^\circ$),
$10^{-5}$ at $20^\circ$, and $4\times10^{-7}$ at $30^\circ$, and for the
$n=1$ mode it is $10^{-6}$ at $25^\circ$ and $5\times10^{-9}$ at $35^\circ$.
On the other hand, large angles reduce the accuracy of all modes, to
$4\times10^{-6}$ for $n=0$ at $\theta=75^\circ$, presumably because the
rotated wave functions become more oscillatory and the contour approaches the
branch point ($\vsub{\theta}{max}=82.1^\circ$).
The best angle therefore depends on the overtone number, and the $n=3$ mode
is obtained only to $4\times10^{-4}$ at $\theta=75^\circ$.

The condition at the horizon is a limitation of the present contours.
It requires $0<\theta+\arg\kH<\pi$, so that a mode with $\re\kH>0$ and
$\im\kH<0$ needs $\theta>-\arg\kH$.
The required angle approaches $90^\circ$ when $\kH$ approaches the negative
imaginary axis, that is, for frequencies close to the half line
$\re\omega=m\vsub{\Omega}{H}$, $\im\omega<s\kappa$ below the threshold
$m\vsub{\Omega}{H}+\rmi s\kappa$ of the horizon continuum.
Different angles on the two sides, as in exterior complex
scaling~\cite{Simon1979ECS}, would remove the competition between the two
conditions in Eq.~\eqref{eq:decay-conditions}, but not this bound, since
$|\theta|<90^\circ$ on either side.
For $a=0.7M$, the $(l,m,n)=(2,2,4)$ mode has $-\arg\kH=84.6^\circ$, which already
exceeds $\vsub{\theta}{max}=82.1^\circ$, so that the overtones with $n\ge4$ of
this multipole are out of reach of a rotation of~$r_*$ about the barrier
region.
This is the reason why the present calculations do not cover the overtone
numbers reached in Ref.~\cite{Lo:2025njp}.
The restriction is tied to the tortoise coordinate on the horizon side
rather than to the complex scaling as such: in a formulation that is regular
at the future horizon, the ingoing condition is a regularity condition and
only the side of infinity has to be scaled, as in the construction of
Ref.~\cite{Stucker:2024bgz}.
Such a formulation is a future problem.

\begin{table}[tb]
\centering
\caption{Overtones of the $(l,m)=(2,2)$ mode for $a=0.7M$, $s=-2$ (uniform CSM, $\jmax=6$, default Gaussian basis) at several rotation angles $\theta$: $\Delta\omega=\vsup{\omega}{CSM}-\vsup{\omega}{Leaver}$ in units of $M^{-1}$. $\vsub{\theta}{min}=\max[-\arg\omega,\,-\arg(\omega-m\vsub{\Omega}{H}-\rmi s\kappa)]$ is the smallest rotation angle for which the mode lies inside both decaying wedges (outgoing at infinity, ingoing at the horizon). n.e.: not exposed ($\theta\le\vsub{\theta}{min}$). $\dagger$: within $3^\circ$ of a rotated continuum; distance to the nearest root of the full spectrum.}
\label{tab:overtones}
\small
\setlength{\tabcolsep}{4pt}
\begin{tabular}{crrrrrrr}
\toprule
& \multicolumn{2}{c}{Leaver} & & \multicolumn{4}{c}{$|\Delta\omega|$ (CSM)} \\
\cmidrule(lr){2-3}\cmidrule(lr){5-8}
$n$ & $\re(M\omega)$ & $\im(M\omega)$ & $\vsub{\theta}{min}$ & $\theta=50^\circ$ & $\theta=60^\circ$ & $\theta=70^\circ$ & $\theta=75^\circ$ \\
\midrule
0 & $0.53260024$ & $-0.08079287$ & $8.6^\circ$ & $1.4\times10^{-10}$ & $1.7\times10^{-10}$ & $1.3\times10^{-8}$ & $4.2\times10^{-6}$ \\
1 & $0.52116077$ & $-0.24423832$ & $25.1^\circ$ & $1.1\times10^{-6}$ & $5.1\times10^{-9}$ & $1.0\times10^{-7}$ & $3.0\times10^{-5}$ \\
2 & $0.49990626$ & $-0.41226154$ & $39.5^\circ$ & $9.4\times10^{-3}$ & $1.1\times10^{-5}$ & $4.1\times10^{-7}$ & $1.3\times10^{-4}$ \\
3 & $0.47133630$ & $-0.58430072$ & $69.4^\circ$ & n.e. & n.e. & $1.4\times10^{-3}{}^{\dagger}$ & $3.9\times10^{-4}$ \\
\bottomrule
\end{tabular}
\end{table}

\subsection{A non-separable model problem}
\label{sec:nonseparable}

The coupled-channel formulation does not use the separability of the
Teukolsky equation.
Non-separable perturbation equations of rotating black holes have been solved
before, with two-dimensional spectral
methods~\cite{Dias:2015wqa,Chung:2023zdq,Ghosh:2023etd} and with
physics-informed neural networks, including a non-separable deformation of
the Teukolsky operator~\cite{Pombo:2025urp,Ferrer-Sanchez:2026kqn}.
Here, we show that the CSM applies to such a problem without change; the
frequency shifts are compared with the first-order perturbation theory in
Sect.~\ref{sec:perturbation}.
To this end, we add to the operator in the square brackets of
Eq.~\eqref{eq:teukolsky-fourier} the term
\begin{align}
-g\,\frac{M}{r}\cos\vartheta
\label{eq:model-perturbation}
\end{align}
with a dimensionless strength $g$.
A term that is a product of a function of~$r$ and a function of~$\vartheta$ is
compatible with the separation of variables only if one of the two factors is
constant.
The corrections to the Teukolsky equation in theories beyond general
relativity are generically not of this
form~\cite{Li:2022pcy,Hussain:2022ins,Cano:2023tmv}, and
Eq.~\eqref{eq:model-perturbation}, which is not derived from a particular
theory, is the simplest example of such terms.
In the coupled radial equations~\eqref{eq:radial-coupled}, it replaces
$\calA(\omega)$ by $\calA(\omega)+g(M/r)C^{(1)}$, so that
\begin{align}
V^{(0)}\to V^{(0)}-g\,\frac{MF}{r}\,C^{(1)},\qquad
[A_0]_{jp,j'p'}\to[A_0]_{jp,j'p'}-g\,C^{(1)}_{jj'}\,[M_{MF/r}]_{pp'},
\label{eq:model-pencil}
\end{align}
with one additional radial matrix of the type~\eqref{eq:radial-matrices}.
The perturbation is of short range, $MF/r=O(r^{-3})$ at infinity and
$O(\rme^{2\kappa r_*})$ at the horizon, so that the boundary conditions, the
continua, and the decay conditions are unchanged.
The pole of $M/r$ at $r=0$ is mapped to $z=-0.70M\pm2\pi\rmi M$ for
$a=0.7M$, which lies outside the sector swept by the rotations with
$\theta<\vsub{\theta}{max}$.
The perturbed problem is again a quadratic eigenvalue problem of the
form~\eqref{eq:qep}, and it can be solved as before.
The identification of the modes, however, has to be modified: since the
solutions do not factorize, the separability criterion and the label $l$ of
Sect.~\ref{sec:identification} are not available.
We therefore start from the eigenpair of a Kerr mode at $g=0$ and follow it to
finite $g$ in small steps, using the Newton iteration of Sect.~\ref{sec:qep}
with the eigenpair of the previous step as the initial guess; in this way,
each eigenvalue is connected continuously to a Kerr mode.
For $g=1$, we have checked that the eigenvalues obtained in this way agree, to
$10^{-13}$, with eigenvalues of the full diagonalization of the perturbed
pencil.

Table~\ref{tab:nonsep} shows the frequencies of the modes that reduce to
$(2,2,0)$ and $(3,2,0)$ for $g\to0$, for $a=0.7M$.
They change by about $10^{-8}$ or less with the rotation angle and by about
$5\times10^{-10}$ or less with the angular truncation for all $g\le4$, that
is, at the same level as in the separable case.
The ratio $\sigma_2/\sigma_1$ of the singular values of the eigenvector, which
is of order $10^{-14}$ for the Kerr modes, grows linearly with $g$ and
reaches $4$--$5\times10^{-3}$ at $g=1$: the solutions are not products of
a radial and an angular function.

\begin{table}[tb]
\centering
\caption{QNM frequencies $M\omega$ of the non-separable model problem~\eqref{eq:model-perturbation} for $a=0.7M$, $s=-2$, $m=2$, as functions of the strength $g$ (uniform scaling, $\theta=60^\circ$, $\jmax=6$); the modes are labeled by their $g\to0$ limits. $\delta_\theta$: largest change of $\omega$ for $\theta=50^\circ$ and $\theta=70^\circ$; $\delta_j$: change for $\jmax=7$; $\delta_1=|\omega-\omega^{(0)}-g\,\omega^{(1)}|$: deviation from the first-order perturbation theory, Eq.~\eqref{eq:first-order}; $\sigma_2/\sigma_1$: ratio of the two largest singular values of the eigenvector (Sect.~\ref{sec:identification}), which vanishes for a separable solution.}
\label{tab:nonsep}
\small
\setlength{\tabcolsep}{4pt}
\begin{tabular}{clrrrrrr}
\toprule
$(l,m,n)$ & $g$ & $\re(M\omega)$ & $\im(M\omega)$ & $\delta_\theta$ & $\delta_j$ & $\delta_1$ & $\sigma_2/\sigma_1$ \\
\midrule
$(2,2,0)$ & 0 & $0.532600243$ & $-0.080792873$ & $1.3\times10^{-8}$ & $6.6\times10^{-14}$ & --- & --- \\
 & 0.1 & $0.533791898$ & $-0.081468456$ & $1.3\times10^{-8}$ & $5.8\times10^{-14}$ & $3.4\times10^{-6}$ & $4.1\times10^{-4}$ \\
 & 0.5 & $0.538564382$ & $-0.084103164$ & $1.2\times10^{-8}$ & $3.6\times10^{-14}$ & $8.5\times10^{-5}$ & $2.1\times10^{-3}$ \\
 & 1 & $0.544534898$ & $-0.087244551$ & $1.2\times10^{-8}$ & $1.8\times10^{-14}$ & $3.4\times10^{-4}$ & $4.2\times10^{-3}$ \\
 & 2 & $0.556442791$ & $-0.093027861$ & $1.1\times10^{-8}$ & $3.0\times10^{-15}$ & $1.3\times10^{-3}$ & $8.4\times10^{-3}$ \\
 & 4 & $0.579820005$ & $-0.102714751$ & $1.2\times10^{-8}$ & $8.9\times10^{-16}$ & $5.3\times10^{-3}$ & $1.7\times10^{-2}$ \\
\addlinespace
$(3,2,0)$ & 0 & $0.759174723$ & $-0.084189646$ & $6.3\times10^{-9}$ & $5.3\times10^{-10}$ & --- & --- \\
 & 0.1 & $0.759604362$ & $-0.084362388$ & $6.4\times10^{-9}$ & $4.9\times10^{-10}$ & $5.0\times10^{-7}$ & $4.7\times10^{-4}$ \\
 & 0.5 & $0.761317951$ & $-0.085044640$ & $6.5\times10^{-9}$ & $3.6\times10^{-10}$ & $1.3\times10^{-5}$ & $2.4\times10^{-3}$ \\
 & 1 & $0.763448729$ & $-0.085878163$ & $6.7\times10^{-9}$ & $2.5\times10^{-10}$ & $5.0\times10^{-5}$ & $4.8\times10^{-3}$ \\
 & 2 & $0.767672814$ & $-0.087483048$ & $7.2\times10^{-9}$ & $1.1\times10^{-10}$ & $2.0\times10^{-4}$ & $9.7\times10^{-3}$ \\
 & 4 & $0.775972142$ & $-0.090462227$ & $8.2\times10^{-9}$ & $1.8\times10^{-11}$ & $7.7\times10^{-4}$ & $2.0\times10^{-2}$ \\
\bottomrule
\end{tabular}
\end{table}

\FloatBarrier
\section{Eigenvectors: normalization, excitation factors, and perturbations}
\label{sec:eigenvectors}

In the previous section, we used the eigenvectors of the quadratic eigenvalue
problem~\eqref{eq:qep} only to identify the modes.
In this section, we use them quantitatively.

\subsection{Residues and the bilinear normalization}
\label{sec:residue}

Let
$\mathcal{D}(\omega)=\rmd^2/\rmd z^2+V^{(0)}+\omega V^{(1)}+\omega^2V^{(2)}$
denote the operator of Eq.~\eqref{eq:scaled-equation} on the contour, and let
\begin{align}
\braket{\psi,\tilde\psi}\equiv\sum_j\int\rmd u\;q(u)\,\psi_j\bigl(z(u)\bigr)\,\tilde\psi_j\bigl(z(u)\bigr)
\label{eq:bilinear}
\end{align}
be the bilinear form in which the matrices~\eqref{eq:A-matrices} are
computed.
The potential matrices are symmetric, so that
$\braket{\psi,\mathcal{D}(\omega)\tilde\psi}=\braket{\mathcal{D}(\omega)\psi,\tilde\psi}$
for functions that decay along the contour, and the pencil $\calP(\omega)$,
which is the matrix of $\mathcal{D}(\omega)$ in the basis, is complex
symmetric.
Let $\omega_n$ be a simple eigenvalue with the eigenvector $c_n$, that is,
$\calP(\omega_n)c_n=0$; since the pencil is symmetric, we also have
$c_n^{T}\calP(\omega_n)=0$.
Let us consider the response $x$ to a source $b$, $\calP(\omega)x=b$, for
$\omega$ close to~$\omega_n$.
Multiplying this equation by~$c_n^{T}$ from the left and using
$\calP(\omega)=\calP(\omega_n)+(\omega-\omega_n)\calP'(\omega_n)+\dotsb$, we
obtain $(\omega-\omega_n)\,c_n^{T}\calP'(\omega_n)x\simeq c_n^{T}b$.
For $\omega\to\omega_n$, the response is dominated by the eigenvector,
$x\simeq\alpha c_n$, and thus $\alpha=c_n^{T}b/[(\omega-\omega_n)N_n]$ with
$N_n\equiv c_n^{T}\calP'(\omega_n)c_n$.
Since this holds for any $b$, the inverse of the pencil has the pole
\begin{align}
\calP(\omega)^{-1}=\frac{c_n^{}c_n^{T}}{(\omega-\omega_n)\,N_n}+(\text{regular}),\qquad
N_n=c_n^{T}\calP'(\omega_n)\,c_n^{}=c_n^{T}\left(A_1+2\omega_nA_2\right)c_n^{} .
\label{eq:residue}
\end{align}
For a linear eigenvalue problem, $\calP(\omega)=H-\omega S$ with a Hamiltonian
matrix $H$, $N_n=-c_n^{T}Sc_n$ is the c-norm of the eigenvector up to the
sign; $N_n$ is its counterpart for the quadratic eigenvalue problem.
In terms of the eigenfunction $\chi_n$, with components
$\chi_{n,j}=\sum_pc_{n,jp}\phi_p$,
\begin{align}
N_n=\Braket{\chi_n,\bigl(V^{(1)}+2\omega_nV^{(2)}\bigr)\chi_n} ,
\label{eq:Nn}
\end{align}
and Eq.~\eqref{eq:residue} is the finite-basis form of the contribution
$\chi_n(z)\chi_n^{T}(z')/[(\omega-\omega_n)N_n]$ of the QNM to the Green
function of $\mathcal{D}(\omega)$.
On the real axis, the integral~\eqref{eq:Nn} does not exist, because QNM
wave functions grow exponentially toward the horizon and toward infinity.
Its definition by a deformation of the integration contour goes back to
Leaver~\cite{Leaver:1986gd} and underlies the bilinear forms for which
Kerr QNMs are orthogonal~\cite{Zimmerman:2014aha,Green:2022htq}, as well as
the radial scalar product with respect to which the radial Teukolsky operator
is self-adjoint~\cite{London:2026rsp,London:2026npk}.
For Kerr QNMs, the norm defined by a biorthogonal product along a general
contour has been evaluated by continuing the radial function to the complex
$r$ plane, and it gives the excitation factors and the first-order shifts of
the frequencies~\cite{Motohashi:2024fwt}.
The normalization~\eqref{eq:Nn} is therefore not new.
In the CSM, however, the contour is the one on which the problem is solved,
the eigenfunctions decay on both sides, and $N_n$ is a single matrix element
of the finite-dimensional pencil, which is available for the coupled-channel
problem at no additional cost.

\subsection{Excitation factors}
\label{sec:excitation}

The amplitude with which a QNM is excited by a given source is the product
of an overlap integral of the source with the mode function and of the
excitation factor, which is a property of the black hole
alone~\cite{Leaver:1986gd,Berti:2006wq,Zhang:2013ksa,Oshita:2021iyn,Motohashi:2024fwt,Kubota:2025hjk}.
Let $\vsup{R}{in}$ be the solution of the radial
equation~\eqref{eq:radial} that is purely ingoing at the horizon, and let its
asymptotic form be
\begin{align}
\vsup{R}{in}\to \vsup{B}{inc}\,r^{-1}\rme^{-\rmi\omega r_*}
+\vsup{B}{ref}\,r^{-2s-1}\rme^{+\rmi\omega r_*}\qquad(r_*\to\infty) .
\end{align}
The QNM frequencies are the zeros of $\vsup{B}{inc}(\omega)$, and the
excitation factor of the mode $\omega_n$ is~\cite{Berti:2006wq,Motohashi:2024fwt,Lo:2025njp}
\begin{align}
B_n=\left.\frac{\vsup{B}{ref}}{2\omega}
\left(\frac{\rmd \vsup{B}{inc}}{\rmd\omega}\right)^{-1}\right|_{\omega=\omega_n},
\label{eq:Bn-def}
\end{align}
where the derivative includes the dependence of the separation constant
on~$\omega$.
The Green function of the radial equation is
$\vsup{R}{in}(r_<)\vsup{R}{up}(r_>)/\mathcal{W}$, where
$\vsup{R}{up}\to r^{-2s-1}\rme^{\rmi\omega r_*}$ is the outgoing solution
and
$\mathcal{W}=\Delta^{s+1}(\vsup{R}{in}\partial_r\vsup{R}{up}-\vsup{R}{up}\partial_r\vsup{R}{in})=2\rmi\omega \vsup{B}{inc}$;
the Liouville transformation maps it to the Green function of the separated
form of $\mathcal{D}(\omega)$ with the same Wronskian.
At $\omega_n$, the two solutions are proportional,
$\vsup{R}{in}=\vsup{B}{ref}\vsup{R}{up}$, and the comparison of the
pole with Eq.~\eqref{eq:residue} gives
\begin{align}
B_n=\frac{\rmi\,Z_n^2}{N_n},
\label{eq:Bn-csm}
\end{align}
where $Z_n$ is the amplitude of the eigenfunction at infinity,
\begin{align}
\chi_{n,j}\to v_j\,Z_n\,r^{-s}\rme^{\rmi\omega_nr_*},\qquad v^{T}v=1 .
\label{eq:ainf}
\end{align}
Note that the right-hand side of Eq.~\eqref{eq:Bn-csm} does not depend on the
normalization of the eigenvector.
Note also that $N_n$ accounts for the dependence of the separation constant
on~$\omega$ in Eq.~\eqref{eq:Bn-def}, although the matrices $A_1$ and $A_2$ do
not contain $A$.
In fact, for $\chi_{n,j}=v_j\chi_n$ with $v^{T}v=1$, Eq.~\eqref{eq:Nn} becomes
$N_n=\int\rmd z\,\chi_n^2\,\partial V/\partial\omega$, where
$V=f_0+\omega f_1+\omega^2-F(A+a^2\omega^2)$ is the potential of the separated
radial equation and
$\partial A/\partial\omega=v^{T}(\rmd\calA/\rmd\omega)v$.
Since $\partial V/\partial\omega=2\omega\,\partial V/\partial(\omega^2)$,
$N_n$ is $2\omega_n$ times the norm squared of the QNM in
Ref.~\cite{Motohashi:2024fwt}, which is defined by a biorthogonal product
along a general contour, for a contour on which its boundary terms vanish;
then, Eq.~\eqref{eq:Bn-csm} agrees with the formula for the excitation factor
in Ref.~\cite{Motohashi:2024fwt}, with the amplitude at infinity defined in
the same way.

The amplitude $Z_n$ cannot be read off from the Gaussian expansion at
large $|z|$, where the eigenfunction is exponentially small.
We therefore compare the eigenfunction with the outgoing solution in the
region of the barrier, where it is large.
Writing $\vsup{R}{up}=\rme^{\rmi\omega r_*}y(r)$ turns
Eq.~\eqref{eq:radial} into an equation for $y$ with polynomial coefficients,
whose only singular points are $r_\pm$ and $\infty$.
On the rotated contour, the outgoing solution is the decaying one, so that it
is fixed uniquely by its asymptotic series in powers of $1/r$, whose leading
term is $r^{-2s-1}$.
We sum this series at a point of the contour with $|\omega r|\simeq30$,
where its smallest term is far below the rounding error, and continue $y$ to
the matching region by Taylor expansions about a sequence of intermediate
points.
With $\vsup{\chi}{up}=\sqrt{P\Delta^s}\,\rme^{\rmi\omega z}\,y$, the
amplitude is
\begin{align}
Z_n^2=\frac{\sum_j\chi_{n,j}(z)^2}{\vsup{\chi}{up}(z)^2},
\label{eq:ainf-match}
\end{align}
which should not depend on the matching point $z$.
We evaluate Eq.~\eqref{eq:ainf-match} at 16 equidistant points of the
contour with $0.25M\le u\le4M$, where the eigenfunction is large, and take the
median of the real parts and of the imaginary parts separately.
The eigenpair is refined beforehand by the Newton iteration of
Sect.~\ref{sec:numerics}.
The separation constant that enters the equation for $y$ is the eigenvalue
of $\calA(\omega_n)$ that belongs to the channel vector of the eigenfunction.
This is the only place where separability is used; it supplies the outgoing
solution, not the eigenfunction or its normalization.

Note that the matching is not essential.
Let $g^{(j)}$ be a function on the contour whose only nonvanishing component
is $g^{(j)}_j=f(u)\,r^{s}\rme^{-\rmi\omega_nr_*}$, where $f$ vanishes on the
horizon side and $f\to1$ for $u\to\infty$; that is, $g^{(j)}$ has the
asymptotic form of an ingoing wave in the $j$th channel.
Since $\mathcal{D}(\omega_n)\chi_n=0$, integrating by parts twice, we obtain
$\braket{\chi_n,\mathcal{D}(\omega_n)g^{(j)}}=-2\rmi\omega_nv_jZ_n$ from the
boundary term at infinity, and thus
\begin{align}
B_n=-\frac{\rmi}{4\omega_n^2N_n}
\sum_j\Braket{\chi_n,\mathcal{D}(\omega_n)g^{(j)}}^2 .
\label{eq:Bn-integral}
\end{align}
In the basis,
$\braket{\chi_n,\mathcal{D}(\omega_n)g^{(j)}}=c_n^{T}d^{(j)}$, where $d^{(j)}$
is the vector of the matrix elements of $\mathcal{D}(\omega_n)g^{(j)}$ with
the basis functions; that is, $B_n$ is given by the
residue~\eqref{eq:residue} of the resolvent between the vectors generated by
an incident wave, which is the form of the pole terms of the scattering
amplitude in the complex-scaled solutions of the Lippmann--Schwinger
equation~\cite{Myo:2014ypa}.
This expression requires only the asymptotic form of the wave at infinity,
not the separation constant or the outgoing solution of the radial equation,
and it applies to the coupled-channel problem as it stands.
We have not examined its numerical accuracy, which depends on how well the
basis represents the tail of the eigenfunction; this is a future problem.

The excitation factor depends on the additive constant of the tortoise
coordinate: a shift $r_*\to r_*+\delta r_*$ multiplies $B_n$
by~$\rme^{-2\rmi\omega_n\delta r_*}$.
We quote $B_n$ for
\begin{align}
r_*=r+\frac{1}{2\kappa_+}\ln\frac{r-r_+}{2M}
-\frac{1}{2\kappa_-}\ln\frac{r-r_-}{2M},
\label{eq:tortoise-standard}
\end{align}
which differs from Eq.~\eqref{eq:tortoise} by the constant $-c_0-2M\ln2$ and
is the convention of Refs.~\cite{Motohashi:2024fwt,Lo:2025njp}; with this
convention, our results reproduce those of Ref.~\cite{Lo:2025njp}.
For the excitation factors with other conventions in the literature, see
Ref.~\cite{Kubota:2025hjk}.
In the Teukolsky normalization, the excitation factor has the dimension
$M^{2s}$, and we give the dimensionless combination $M^{-2s}B_n$; the values
in units of $2M=1$, as in Ref.~\cite{Motohashi:2024zenodo}, are $2^{-2s}$
times larger.

The 16 values scatter by $10^{-6}$ to $6\times10^{-5}$ of $|B_n|$ for the
modes considered below.
This scatter is the pointwise error of the Gaussian expansion of the
eigenfunction, which oscillates along the contour and decreases with the
size of the basis.
Its size is what one expects for a complex-symmetric problem, in which the
eigenvalue is stationary with respect to the eigenvector: the error
of~$\omega_n$ is then of second order in the error of the eigenfunction, and a
frequency error of $10^{-10}M^{-1}$ corresponds to an error of the
eigenfunction of order $10^{-5}$.
The central value is much less sensitive.
We estimate its error from its change under variations of the matching and
of the numerical setting, which are listed in Table~\ref{tab:excitation_conv}
for three modes at $a=0.7M$.
In this table, $\Delta B$ and $\Delta\omega$ denote the changes of~$B_n$ and
$\omega_n$ from their values in the default setting, and $|\Delta B|/|B|$ is
the change relative to the default value; in the last row, they denote the
differences of the default values from those of the data release of
Ref.~\cite{Lo:2025njp} and of Leaver's method, respectively.
Other matching windows and other estimators (the mean of the 16 values, or
the median or the average of the values at 201 equidistant points of the same
window) change $B_n$ by $4\times10^{-8}$ to
$9\times10^{-7}$ of $|B_n|$, and the basis by $6\times10^{-8}$ to
$9\times10^{-7}$.
The rotation angle changes it by $2\times10^{-7}$ for the fundamental modes
and by $3\times10^{-6}$ for the overtone, which lies closer to the rotated
continuum.
The quadrature, the point at which the asymptotic series is summed, and the
angular truncation change it by less than $10^{-8}$.
We therefore expect the excitation factors of well-exposed modes to be
accurate to a few times $10^{-7}$ of $|B_n|$.

\begin{table}[tb]
\centering
\caption{Dependence of the frequencies and excitation factors of three modes on the numerical setting, for $a=0.7M$, $s=-2$, $m=2$. Default setting: uniform scaling with $\theta=60^\circ$, $\jmax=6$, the basis~\eqref{eq:default-basis} ($N_b=16$) with $\varepsilon=10^{-10}$, the quadrature of Sect.~\ref{sec:matrix-elements} (eight-point rule on panels of width $0.25M$ for $|u|\le280M$), and, for the matching, the componentwise median of Eq.~\eqref{eq:ainf-match} at 16 equidistant points of the window $0.25M\le u\le4M$, with the asymptotic series summed at $|\omega r|\simeq30$. Each row changes the item given in the first column, with the other items at their default, and gives $|\Delta\omega|$ (in units of $M^{-1}$) and $|\Delta B|/|B|$, where $\Delta\omega$ and $\Delta B$ are the changes of the frequency and of the excitation factor from their default values and $B$ in the denominator is the default value. The items above the first gap change only the matching (another window with 16 points, the mean of the 16 values, the median or the average of the values at 201 equidistant points of the default window, and another point at which the series is summed), so that the frequency is unchanged. Reference: $\Delta\omega$ and $\Delta B$ are the differences of the default values from Leaver's method and from the data release of Ref.~\cite{Lo:2025njp}, respectively.}
\label{tab:excitation_conv}
\footnotesize
\setlength{\tabcolsep}{3pt}
\begin{tabular}{lrrrrrr}
\toprule
 & \multicolumn{2}{c}{$(2,2,0)$} & \multicolumn{2}{c}{$(3,2,0)$} & \multicolumn{2}{c}{$(2,2,1)$} \\
\cmidrule(lr){2-3}\cmidrule(lr){4-5}\cmidrule(lr){6-7}
Changed item & $|\Delta\omega|$ & $|\Delta B|/|B|$ & $|\Delta\omega|$ & $|\Delta B|/|B|$ & $|\Delta\omega|$ & $|\Delta B|/|B|$ \\
\midrule
Window $[0.25M,2M]$ & --- & $6.3\times10^{-8}$ & --- & $5.2\times10^{-8}$ & --- & $1.5\times10^{-7}$ \\
Window $[M,4M]$ & --- & $2.6\times10^{-7}$ & --- & $2.5\times10^{-7}$ & --- & $3.6\times10^{-8}$ \\
Window $[2M,8M]$ & --- & $3.7\times10^{-7}$ & --- & $8.7\times10^{-7}$ & --- & $1.8\times10^{-7}$ \\
Window $[0.5M,6M]$ & --- & $2.3\times10^{-7}$ & --- & $1.8\times10^{-7}$ & --- & $4.0\times10^{-7}$ \\
Mean of 16 values & --- & $5.0\times10^{-8}$ & --- & $7.0\times10^{-8}$ & --- & $1.2\times10^{-7}$ \\
Median of 201 values & --- & $9.5\times10^{-8}$ & --- & $1.5\times10^{-7}$ & --- & $2.1\times10^{-7}$ \\
Average of 201 values & --- & $9.2\times10^{-8}$ & --- & $2.3\times10^{-7}$ & --- & $1.3\times10^{-7}$ \\
Series at $|\omega r|\simeq50$ & --- & $2.4\times10^{-15}$ & --- & $2.3\times10^{-15}$ & --- & $2.5\times10^{-15}$ \\
\addlinespace
Panel width $0.125M$ & $<10^{-15}$ & $1.6\times10^{-14}$ & $<10^{-15}$ & $3.1\times10^{-15}$ & $5.6\times10^{-15}$ & $1.8\times10^{-13}$ \\
12-point rule & $<10^{-15}$ & $1.1\times10^{-14}$ & $<10^{-15}$ & $5.7\times10^{-15}$ & $5.7\times10^{-15}$ & $1.5\times10^{-13}$ \\
$|u|\le400M$ & $<10^{-15}$ & $9.5\times10^{-15}$ & $<10^{-15}$ & $6.1\times10^{-15}$ & $5.2\times10^{-15}$ & $1.6\times10^{-13}$ \\
$N_b=20$ & $4.8\times10^{-10}$ & $1.2\times10^{-7}$ & $3.1\times10^{-10}$ & $1.6\times10^{-7}$ & $1.6\times10^{-8}$ & $9.2\times10^{-7}$ \\
$\varepsilon=10^{-12}$ & $3.0\times10^{-10}$ & $9.9\times10^{-8}$ & $1.9\times10^{-10}$ & $5.5\times10^{-8}$ & $8.1\times10^{-9}$ & $4.2\times10^{-7}$ \\
$\theta=70^\circ$ & $1.3\times10^{-8}$ & $2.5\times10^{-7}$ & $6.3\times10^{-9}$ & $1.9\times10^{-7}$ & $1.1\times10^{-7}$ & $2.7\times10^{-6}$ \\
$\jmax=7$ & $6.6\times10^{-14}$ & $9.2\times10^{-13}$ & $5.3\times10^{-10}$ & $5.2\times10^{-9}$ & $1.4\times10^{-13}$ & $1.3\times10^{-12}$ \\
\addlinespace
Reference & $1.7\times10^{-10}$ & $1.5\times10^{-8}$ & $4.3\times10^{-10}$ & $1.2\times10^{-7}$ & $5.1\times10^{-9}$ & $2.8\times10^{-7}$ \\
\bottomrule
\end{tabular}
\end{table}

\begin{table}[tb]
\centering
\caption{Excitation factors $M^{4}B_{lmn}$ of gravitational QNMs ($s=-2$) in the Teukolsky normalization, Eq.~\eqref{eq:Bn-def}, obtained from the CSM eigenvectors by Eq.~\eqref{eq:Bn-csm} (uniform scaling, $\theta=60^\circ$; $\jmax=6$ for $m=2$ and $\jmax=7$ for $m=3$ at $a=0.7M$). $\delta_\theta$ and $\delta_j$ are the changes of $B_{lmn}$ when the rotation angle is increased to $70^\circ$ and when $\jmax$ is increased by one, respectively (for $a=0$ the channels decouple). The last three columns are the values of the data release of Ref.~\cite{Lo:2025njp}, rounded to six decimal places, and the relative difference $|\Delta B|/|B|$ between the unrounded values of the two calculations, where $\Delta B$ is the difference of our value from that of the data release.}
\label{tab:excitation}
\small
\setlength{\tabcolsep}{2pt}
\begin{tabular}{ccrrrrrrr}
\toprule
 & & \multicolumn{4}{c}{CSM} & \multicolumn{3}{c}{Ref.~\cite{Lo:2025njp}} \\
\cmidrule(lr){3-6}\cmidrule(lr){7-9}
$a/M$ & $(l,m,n)$ & $\re B$ & $\im B$ & $\delta_\theta$ & $\delta_j$ & $\re B$ & $\im B$ & $|\Delta B|/|B|$ \\
\midrule
0.0 & $(2,2,0)$ & $0.0015992$ & $-0.0010548$ & $2.3\times10^{-9}$ & --- & $0.001599$ & $-0.001055$ & $1.8\times10^{-8}$ \\
0.0 & $(2,2,1)$ & $-0.0050680$ & $0.0042323$ & $2.2\times10^{-6}$ & --- & $-0.005070$ & $0.004232$ & $3.3\times10^{-4}$ \\
\addlinespace
0.0 & $(3,3,0)$ & $-0.0019227$ & $0.0001361$ & $5.2\times10^{-9}$ & --- & $-0.001923$ & $0.000136$ & $5.9\times10^{-8}$ \\
0.0 & $(3,3,1)$ & $0.0069897$ & $0.0024899$ & $3.2\times10^{-8}$ & --- & $0.006990$ & $0.002490$ & $5.7\times10^{-8}$ \\
\addlinespace
0.7 & $(2,2,0)$ & $0.0029672$ & $0.0106385$ & $2.8\times10^{-9}$ & $1.0\times10^{-14}$ & $0.002967$ & $0.010638$ & $1.5\times10^{-8}$ \\
0.7 & $(2,2,1)$ & $0.0056332$ & $-0.0639967$ & $1.8\times10^{-7}$ & $8.6\times10^{-14}$ & $0.005633$ & $-0.063997$ & $2.8\times10^{-7}$ \\
0.7 & $(3,2,0)$ & $-0.0002668$ & $-0.0064790$ & $1.3\times10^{-9}$ & $3.3\times10^{-11}$ & $-0.000267$ & $-0.006479$ & $1.2\times10^{-7}$ \\
0.7 & $(3,2,1)$ & $-0.0222567$ & $0.0305068$ & $6.8\times10^{-8}$ & $1.5\times10^{-10}$ & $-0.022257$ & $0.030507$ & $2.6\times10^{-7}$ \\
0.7 & $(4,2,0)$ & $-0.0014163$ & $0.0043796$ & $2.6\times10^{-9}$ & $2.2\times10^{-8}$ & $-0.001416$ & $0.004380$ & $4.5\times10^{-6}$ \\
0.7 & $(4,2,1)$ & $0.0275850$ & $-0.0116153$ & $5.1\times10^{-8}$ & $8.0\times10^{-8}$ & $0.027585$ & $-0.011615$ & $2.5\times10^{-6}$ \\
\addlinespace
0.7 & $(3,3,0)$ & $0.0088667$ & $-0.0088128$ & $2.4\times10^{-8}$ & $1.2\times10^{-13}$ & $0.008867$ & $-0.008813$ & $1.8\times10^{-7}$ \\
0.7 & $(3,3,1)$ & $-0.0886859$ & $0.0054985$ & $1.4\times10^{-6}$ & $6.1\times10^{-13}$ & $-0.088686$ & $0.005499$ & $3.4\times10^{-7}$ \\
0.7 & $(4,3,0)$ & $-0.0063986$ & $0.0038383$ & $1.2\times10^{-8}$ & $1.1\times10^{-10}$ & $-0.006399$ & $0.003838$ & $2.2\times10^{-7}$ \\
\bottomrule
\end{tabular}
\end{table}

Table~\ref{tab:excitation} shows the results for $s=-2$, together with the
values of the data release that accompanies
Ref.~\cite{Lo:2025njp}\footnote{\texttt{https://ricokaloklo.github.io/kerr-qnm-qnef}.}
and the relative difference $|\Delta B|/|B|$ between the unrounded values of
the two calculations, where $\Delta B$ denotes the difference of our value
from that of the data release.
For ten of the thirteen modes, this difference is below $4\times10^{-7}$,
which is consistent with the estimate above.
For the two modes with $l=4$ and $m=2$ it is $5\times10^{-6}$ and
$3\times10^{-6}$, which is the size of the change $\delta_j$ under the
angular truncation.
In absolute terms, the values change by $10^{-9}$ to $2\times10^{-8}$ for the
fundamental modes and by at most $2\times10^{-6}$ for the first overtones when
the rotation angle is changed from $60^\circ$ to $70^\circ$, and by less than
$10^{-7}$
when $\jmax$ is increased by one.
The remaining mode is the first overtone of the $l=2$ mode of the
Schwarzschild black hole.
At $\theta=60^\circ$, this mode lies only $22^\circ$ from the rotated
continuum, its frequency is accurate only to $3\times10^{-6}$, and its
excitation factor differs from the reference value by $2\times10^{-6}$, or
$3\times10^{-4}$ of $|B_n|$, which is also its $\delta_\theta$; at
$\theta=70^\circ$, the difference is $2\times10^{-8}$.
Thus, as for the frequencies, the stability under a change of the contour is
a usable indicator of the error.
All modes of a given $m$ are obtained from the eigenvectors of a single
diagonalization.
This includes the modes with $l>|m|$, such as $(3,2,0)$, whose eigenvectors
have sizable components in several channels and for which the factorized
form~\eqref{eq:ainf} is a non-trivial property of the solution.

\begin{figure}[t]
\centering
\includegraphics[width=0.6\textwidth]{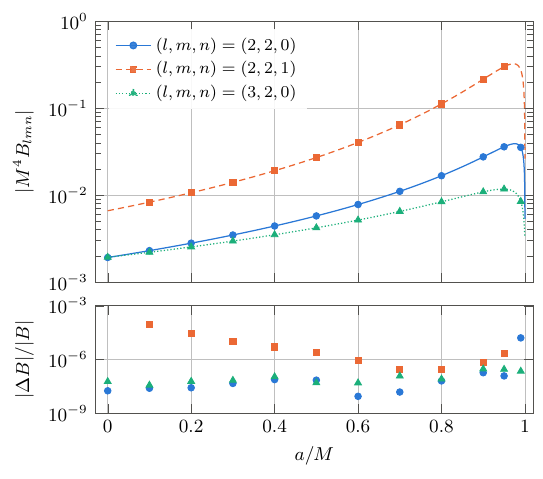}
\caption{Upper panel: absolute values of the excitation factors
$M^4B_{lmn}$ of three gravitational QNMs with $m=2$ as functions of the
spin.
Symbols: from the CSM eigenvectors (uniform scaling, $\theta=60^\circ$,
$\jmax=6$ for $a/M\le0.8$ and $\jmax=7$ above).
Lines: data release of Ref.~\cite{Lo:2025njp}.
Lower panel: relative difference between the two.
The points of the $(2,2,1)$ mode at $a=0$ and $a/M=0.99$ are omitted (see
text).}
\label{fig:excitation_spin}
\end{figure}

Figure~\ref{fig:excitation_spin} shows the spin dependence of $|B_{lmn}|$ for
three modes with $m=2$, obtained with $\theta=60^\circ$ and the angular
truncations of Table~\ref{tab:spin_scan}, together with the data of
Ref.~\cite{Lo:2025njp}.
For the two fundamental modes the relative difference is below
$3\times10^{-7}$ up to $a/M=0.95$; at $a/M=0.99$ it is $2\times10^{-5}$ for
the $(2,2,0)$ mode.
For the $(2,2,1)$ mode it decreases from $9\times10^{-5}$ at $a/M=0.1$ to
$3\times10^{-7}$ at $a/M=0.7$ and $0.8$, as the mode moves away from the
rotated continuum, and increases again to $2\times10^{-6}$ at $a/M=0.95$.
We have omitted the points for which the frequency itself differs from
Leaver's value by more than $10^{-6}$: these are the $(2,2,1)$ mode at $a=0$
and at $a/M=0.99$, where the frequency errors are $3\times10^{-6}$ and
$2\times10^{-4}$.

We have also compared our excitation factors with the data release of
Ref.~\cite{Motohashi:2024zenodo}, which gives them to 16 digits.
The relative differences between the two data releases are below
$3\times10^{-9}$ for the modes and the spins considered here, so that the
above statements hold for both as they stand; to the digits shown in
Tables~\ref{tab:excitation_conv} and~\ref{tab:excitation}, only the relative
difference of $1.5\times10^{-8}$ for the $(2,2,0)$ mode at $a=0.7M$ changes, to
$1.6\times10^{-8}$.

\subsection{First-order perturbation theory}
\label{sec:perturbation}

The residue~\eqref{eq:residue} also gives the response of an eigenvalue to a
small change $\delta\calP$ of the pencil,
$\delta\omega_n=-c_n^{T}\,\delta\calP(\omega_n)\,c_n^{}/N_n$.
For the model problem of Sect.~\ref{sec:nonseparable},
Eq.~\eqref{eq:model-pencil}, this gives
\begin{align}
\omega_n^{(1)}\equiv\frac{\rmd\omega_n}{\rmd g}\bigg|_{g=0}
=\frac{1}{N_n}\sum_{j,j'}\sum_{p,p'}c_{n,jp}\,C^{(1)}_{jj'}\,[M_{MF/r}]_{pp'}\,c_{n,j'p'} .
\label{eq:first-order}
\end{align}
This is the eigenvalue perturbation theory that is used for the shifts of
QNM frequencies of black holes beyond
Kerr~\cite{Zimmerman:2014aha,Mark:2014aja,Hussain:2022ins,Lestingi:2026spt}
and that is written in terms of the biorthogonal product in
Ref.~\cite{Motohashi:2024fwt}, with the contour-regularized bilinear form
realized by the scaling contour.
For the three lowest modes with $m=2$ at $a=0.7M$, we find
\begin{align}
M\omega^{(1)}_{220}&=0.0119127-0.0067896\,\rmi,\notag\\
M\omega^{(1)}_{221}&=0.0097049-0.0085561\,\rmi,\\
M\omega^{(1)}_{320}&=0.0042989-0.0017318\,\rmi,\notag
\end{align}
with differences of $3\times10^{-9}$, $1\times10^{-8}$, and
$4\times10^{-10}$ between $\theta=60^\circ$ and $70^\circ$.
The deviation $\delta_1$ of the frequencies in Table~\ref{tab:nonsep} from
the first-order result is quadratic in~$g$,
$\delta_1\simeq3.4\times10^{-4}g^2$ for the $(2,2,0)$ mode and
$5.0\times10^{-5}g^2$ for the $(3,2,0)$ mode over the whole range
$0.1\le g\le4$.
Thus, the two calculations, one non-perturbative in~$g$ and one using
only the unperturbed eigenvector, are consistent with each other.

\FloatBarrier
\section{Conclusion}
\label{sec:conclusion}

In this paper, we formulated the complex scaling method for the quasinormal
modes of Kerr black holes.
Instead of separating the angular dependence, we expanded the Teukolsky
variable in spin-weighted spherical harmonics; then, the frequency enters the
coupled radial equations only through explicit polynomials of second degree,
and the complex-scaled problem in a Gaussian basis becomes a quadratic
eigenvalue problem, which is solved by one diagonalization of a linearized
problem of twice the dimension.
The separation constant does not have to be computed in advance; it is
recovered from the eigenvectors.

The complex scaling of the Kerr problem has two features that have no
counterpart in the nonrotating problems treated before.
First, the inverse tortoise map has branch points at the images of
$r^2+a^2=0$, which restrict the admissible contours and bound the angle of a
uniform rotation about the barrier region by $75.6^\circ$ to $90^\circ$,
depending on the spin; for $a>0$, they belong to the tortoise coordinate, not
to the Teukolsky equation.
Secondly, the horizon side has the wave number
$\omega-m\vsub{\Omega}{H}-\rmi s\kappa$, which leads to a second rotated
continuum and to a second decay condition; for the third overtone of the
$(2,2)$ mode at $a=0.7M$, this condition, rather than the one at infinity,
determines the minimal rotation angle, and for the fourth and higher
overtones, it cannot be satisfied with an admissible rotation of~$r_*$.

Numerically, the method reproduces the frequencies of Leaver's method to
$10^{-10}M^{-1}$ at moderate spins and to better than $4\times10^{-8}M^{-1}$
up to $a/M=0.99$ for the fundamental modes with $m=2$, and to
$2\times10^{-10}$ in $2M\omega$ for the $l=2$ modes with $m=0$ and $\pm1$ up to
$a/M=0.9998$, with a fixed basis of 119 functions per channel; scalar and
electromagnetic modes at $a/M=0.7$ are reproduced to $2\times10^{-10}M^{-1}$.
At $a=0.7M$, the diagonalizations at three rotation angles have fifteen stable
eigenvalues in common, which are the modes with $l=2$, \dots, $6$ and
$n\le3$.
Their accuracy is determined by two factors that can be controlled: the
angular truncation, which requires $\jmax\gtrsim l+3$, and the angular
distance of the mode from the rotated continua, which favors different
rotation angles for different overtones.
Note that rotation angles above $45^\circ$, which the higher overtones
require, can be used because the potentials are evaluated on the contour
itself.

The formulation does not assume the separation of variables.
For a model perturbation that depends on both $r$ and $\vartheta$, we solved
the coupled-channel problem without any change of the method, with the same
stability under changes of the contour and of the angular truncation as for
Kerr.
Thus, the method is not specific to the Kerr problem: it requires that the
coefficients of the equation are polynomials in~$\omega$ and can be continued
analytically to the scaling contour, and that the angular dependence can be
projected onto spin-weighted spherical harmonics.

Then, we used the eigenvectors in two ways.
The finite-dimensional resolvent $\calP(\omega)^{-1}$ has poles at the
eigenvalues with residues $c\,c^{T}/[c^{T}(A_1+2\omega A_2)c]$; this is
nothing but the bilinear normalization of QNMs on the scaling contour.
Together with the amplitude of the eigenfunction at infinity, it gives the
excitation factors, which are consistent with the data of
Refs.~\cite{Motohashi:2024zenodo,Lo:2025njp} within relative differences
between $10^{-8}$ and a few
$10^{-6}$ for modes that are well separated from the rotated continua; all
modes of a given $m$ are obtained from one diagonalization, and their error
can be estimated from the stability under changes of the matching, the
basis, and the contour.
The same normalization gives the first-order shift of a QNM frequency under a
perturbation of the equation as a matrix element; for the model problem, it
agrees with the non-perturbative frequencies up to terms quadratic in the
strength of the perturbation.

The present approach is not intended to replace the continued-fraction
solvers in accuracy or speed for a single mode, or the complex-path
integration in the range of overtones.
It requires no initial guess, gives many modes of a given $m$ at once, and
provides the QNMs as eigenvectors of a complex-symmetric matrix problem, with
the discretized continua in the same spectrum.
With the present contours, however, the overtones with $n\ge4$ of the $(2,2)$
mode at $a=0.7M$ are not exposed.
A formulation that is regular at the horizon would remove this restriction;
this is a future problem.

It is interesting to decompose the response into QNM and continuum
contributions, as in the nonrotating
cases~\cite{Ogawa:2026sds,Morikawa:2026rlr}; this requires the completeness
relation of the linearized problem, and a natural target is the superradiant
scattering at real frequencies.
It is also interesting to apply the formulation to perturbation equations
that do not separate, such as the modified Teukolsky equations of theories
beyond general relativity~\cite{Li:2022pcy,Hussain:2022ins,Cano:2023tmv}, for
which the angular dependence of the correction terms is again projected onto
spin-weighted spherical harmonics, or to the coupled gravitational and
electromagnetic perturbations of Kerr--Newman black holes, which were first
computed as a two-dimensional problem~\cite{Dias:2015wqa} and for which an
exact separation has recently been found~\cite{Hintz:2026jiw,Destounis:2026ljd};
in the latter case, the separated results would provide a test of a
coupled-channel treatment in which additional channels replace the single
Teukolsky variable.
The QNMs of the coupled perturbations have also been computed for
Kerr--Newman--de Sitter black holes~\cite{Sarkar:2026xkq}, to which the
present approach could be extended together with the complex scaling for de
Sitter black holes~\cite{Ogawa:2026sds}.
We hope that the present approach, when further developed, will be useful to
investigate the QNMs of such non-separable problems.

\section*{Acknowledgements}
This work was partially supported by Japan Society for the Promotion of Science (JSPS) Grant-in-Aid for Scientific Research Grant Number JP25K17402 (O.M.).
This work was supported in part by the COREnet project of RCNP, The University of Osaka (No.\ COREnet065 [O.M.\ and S.O.]).
O.M.\ acknowledges the RIKEN Special Postdoctoral Researcher Program and RIKEN FY2025 Incentive Research Projects.

The numerical code and a draft of this manuscript were prepared with the assistance of the
AI system Claude (Anthropic), including its coding agent Claude Code; the authors checked
all results and take full responsibility for the content.

\appendix

\section{Spin-weighted spherical harmonics and angular coupling coefficients}
\label{app:angular}

We use the spin-weighted spherical
harmonics~\cite{Newman:1966ub,Goldberg:1966uu} in the explicit form
\begin{align}
\sY{l}{m}(\vartheta,\varphi)
&=(-1)^m\sqrt{\frac{(l+m)!\,(l-m)!\,(2l+1)}{4\pi\,(l+s)!\,(l-s)!}}\;
\sin^{2l}\!\frac{\vartheta}{2}
\notag\\
&\qquad\times\sum_{r}\binom{l-s}{r}\binom{l+s}{r+s-m}(-1)^{l-r-s}
\cot^{2r+s-m}\!\frac{\vartheta}{2}\;\rme^{\rmi m\varphi},
\label{eq:sYlm}
\end{align}
for integers $s$, $m$, and $l\ge\max(|s|,|m|)$, where the sum runs over
$\max(0,m-s)\le r\le\min(l-s,l+m)$.
Equivalently,
\begin{align}
\sY{l}{m}(\vartheta,\varphi)=(-1)^s\sqrt{\frac{2l+1}{4\pi}}\;
d^{\,l}_{m,-s}(\vartheta)\,\rme^{\rmi m\varphi},
\label{eq:sYlm-d}
\end{align}
with Wigner's function
$d^{\,l}_{m'm}(\vartheta)=\bra{l,m'}\rme^{-\rmi\vartheta J_y}\ket{l,m}$.
For $s=0$, these are the ordinary spherical harmonics with the
Condon--Shortley phase.
They are orthonormal,
$\int\rmd\Omega\,\sY{l}{m}^*\,\sY{l'}{m'}=\delta_{ll'}\delta_{mm'}$, and are
the regular solutions of the angular equation~\eqref{eq:angular} for
$a\omega=0$: $\mathcal{L}_s\,\sY{l}{m}=-\Lambda_l\,\sY{l}{m}$ with
$\Lambda_l=l(l+1)-s(s+1)$.

Since $\cos\vartheta=d^{\,1}_{00}(\vartheta)$, the Clebsch--Gordan series
\begin{align}
d^{\,j}_{m,-s}(\vartheta)\,d^{\,1}_{00}(\vartheta)
=\sum_{j'}\braket{j,m;1,0|j',m}\,\braket{j,-s;1,0|j',-s}\,
d^{\,j'}_{m,-s}(\vartheta),
\end{align}
where $\braket{j_1,m_1;j_2,m_2|j,m}$ are Clebsch--Gordan coefficients,
and Eq.~\eqref{eq:sYlm-d} give the matrix elements of $\cos\vartheta$
between harmonics of the same spin weight,
\begin{align}
\int\rmd\Omega\;\sY{j'}{m}^{*}\,\cos\vartheta\;\sY{j}{m}
=\sqrt{\frac{2j+1}{2j'+1}}\,
\braket{j,m;1,0|j',m}\,
\braket{j,-s;1,0|j',-s} .
\end{align}
They vanish unless $|j-j'|\le1$.
Inserting the explicit coefficients gives the
recurrence~\eqref{eq:cos-recurrence} with the
coefficients~\eqref{eq:alpha-beta}, and applying it twice gives
Eq.~\eqref{eq:C2}.
A different phase convention for the harmonics changes the signs
of~$\alpha_j$ and of the channel components of the eigenvectors, but none of
the frequencies, separation constants, or excitation factors.
As an example, for $s=-2$ and $m=2$, the matrices in the channels $j=2$, $3$, and $4$ are
\begin{align}
C^{(1)}=
\begin{pmatrix}
\frac{2}{3}&\frac{\sqrt{35}}{21}&0\\[3pt]
\frac{\sqrt{35}}{21}&\frac{1}{3}&\frac{\sqrt7}{7}\\[3pt]
0&\frac{\sqrt7}{7}&\frac{1}{5}
\end{pmatrix},
\qquad
C^{(2)}=
\begin{pmatrix}
\frac{11}{21}&\frac{\sqrt{35}}{21}&\frac{\sqrt5}{21}\\[3pt]
\frac{\sqrt{35}}{21}&\frac{1}{3}&\frac{8\sqrt7}{105}\\[3pt]
\frac{\sqrt5}{21}&\frac{8\sqrt7}{105}&\frac{139}{385}
\end{pmatrix}.
\end{align}
The last diagonal element illustrates the remark below Eq.~\eqref{eq:C2}:
$[(C^{(1)})^2]_{44}=32/175$, whereas $C^{(2)}_{44}=139/385$; the difference
$\alpha_5^2=49/275$ is the contribution of the channel $j=5$.

\section{Analytic continuation of the inverse tortoise map}
\label{app:tortoise}

In this appendix, we locate the branch points of the inverse function $r(z)$
of Eq.~\eqref{eq:tortoise}, derive the bound~\eqref{eq:theta-max} on the
rotation angle, and describe how we compute $r(z)$ on the contour.

\begin{figure}[t]
\centering
\includegraphics[width=0.62\textwidth]{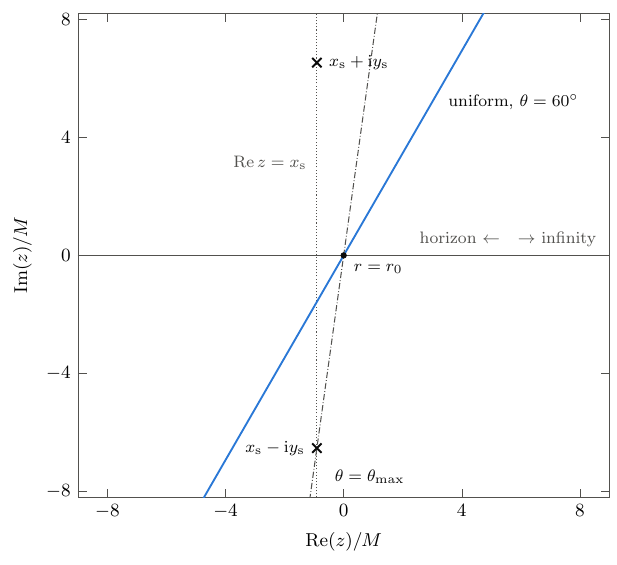}
\caption{Complex $r_*$ plane for $a=0.7M$.
Crosses: the branch points $\vsub{x}{s}\pm\rmi \vsub{y}{s}$ of the inverse tortoise map
$r(z)$ closest to the real axis, Eq.~\eqref{eq:xs-ys}; all other branch points
lie on the dotted line $\re z=\vsub{x}{s}$, farther from the real axis.
Solid line: uniform scaling~\eqref{eq:uniform} with $\theta=60^\circ$.
Dash-dotted line: the limiting uniform contour with
$\theta=\vsub{\theta}{max}=82.1^\circ$, Eq.~\eqref{eq:theta-max}.
The origin is the image of $r=r_0$.}
\label{fig:contours}
\end{figure}

The inverse function is singular where $\rmd r_*/\rmd r=P/\Delta$ vanishes,
that is, at the images $z=r_*(\pm\rmi a)$ of the points $r=\pm\rmi a$; there,
$r(z)$ has square-root branch points, and the potentials, which have poles at
$P=0$ in the $r$ plane, are singular.
Note that, for $a>0$, $r=\pm\rmi a$ are not singular points of the radial
Teukolsky equation~\eqref{eq:radial}, whose only singular points are
$r=r_\pm$ and $r=\infty$ (in the Schwarzschild limit, they merge into
$r=0=r_-$).
These singularities restrict the contour only because we scale $r_*$ rather
than $r$.

The positions of the branch points follow from Eq.~\eqref{eq:tortoise} with
$r=\pm\rmi a$.
The logarithms in Eq.~\eqref{eq:tortoise} are multivalued, but their
different determinations differ only by imaginary constants; thus, all the
images lie on a single vertical line, $\re z=\vsub{x}{s}$.
On the sheet that is connected to the real axis, the images closest to the
real axis are $z=\vsub{x}{s}\pm\rmi\vsub{y}{s}$ with
\begin{align}
\vsub{x}{s}&=\frac{1}{4\kappa_+}\ln\frac{2r_+}{M}-\frac{1}{4\kappa_-}\ln\frac{2r_-}{M}+c_0,\\
\vsub{y}{s}&=a+\frac{1}{2\kappa_+}\left[\pi-\arctan\frac{a}{r_+}\right]
-\frac{1}{2\kappa_-}\left[\pi-\arctan\frac{a}{r_-}\right].
\label{eq:xs-ys}
\end{align}
Here, the real part $\vsub{x}{s}$ comes from the moduli
$|\rmi a-r_\pm|=\sqrt{r_\pm^2+a^2}=\sqrt{2Mr_\pm}$, and the imaginary part
$\vsub{y}{s}$ comes from $\im r=a$ and from the arguments
$\pi-\arctan(a/r_\pm)$ of $\rmi a-r_\pm$.
For $a\to0$, they become $z=(2\ln2-3)M\pm2\pi\rmi M$, which are nothing but
the images of the Schwarzschild singularity $r=0$.
With the choice of~$r_0$ in Sect.~\ref{sec:inverse-map}, one finds
$\vsub{x}{s}<0$ for all $0\le a<M$, and $\vsub{x}{s}\to0$ for $a\to M$; that
is, the branch points lie on the horizon side of the origin of the contour.

A contour is an admissible deformation of the real axis only if it can be
reached without crossing these branch points, that is, if it crosses the line
$\re z=\vsub{x}{s}$ between them, $|\im z|<\vsub{y}{s}$.
The right half of any contour with $\re z>0$ is unrestricted.
For the uniform scaling~\eqref{eq:uniform}, the left half crosses the line at
$\im z=-|\vsub{x}{s}|\tan\theta$, which gives the bound~\eqref{eq:theta-max}.
The bound depends on the center of the rotation through $\vsub{x}{s}$.
Figure~\ref{fig:contours} shows the branch points and uniform contours for
$a=0.7M$.

In practice, we compute $r(z(u))$ at the quadrature nodes of the potential
matrices (Appendix~\ref{app:gauss}) by Newton iteration on
Eq.~\eqref{eq:tortoise}, following the contour from $z=0$, where $r=r_0$,
separately toward $u>0$ and $u<0$ in steps $|\Delta z|\le0.25M$.
The unknown is $\ln(r-r_+)$ rather than $r$, which keeps the relative accuracy
of $r-r_+$ near the horizon and follows the winding of~$r$ around $r_+$ for
$\re z\to-\infty$ without any explicit choice of branch; the second logarithm
is kept continuous along the path.

\section{Matrix elements of the quadratic eigenvalue problem}
\label{app:gauss}

We list the matrix elements of the quadratic eigenvalue
problem~\eqref{eq:qep} as they are used in the calculations, for the uniform
scaling~\eqref{eq:uniform}, $z=\rme^{\rmi\theta}u$, $q=\rme^{\rmi\theta}$.
The indices $\mu$, $\mu'$ label the Gaussians and $p$, $p'$ the orthogonalized
radial functions built from them.

\paragraph{Matrices of the eigenvalue problem}
The unknown vector $c$ has the components $c_{jp}$, with a channel
$j=\jmin$, \dots, $\jmax$ and a radial function $\tilde\phi_p(u)$,
$p=1$, \dots, $\vsub{N}{r}$; its dimension is $D=\vsub{N}{c}\vsub{N}{r}$ with
$\vsub{N}{c}=\jmax-\jmin+1$.
The matrices of Eq.~\eqref{eq:qep} are those of Eq.~\eqref{eq:A-matrices},
\begin{align}
[A_0]_{jp,j'p'}&=\delta_{jj'}\left(T_{pp'}+[M_{f_0}]_{pp'}-\Lambda_j\,[M_F]_{pp'}\right),\notag\\
[A_1]_{jp,j'p'}&=\delta_{jj'}\,[M_{f_1}]_{pp'}-2as\,C^{(1)}_{jj'}\,[M_F]_{pp'},\label{eq:A-components}\\
[A_2]_{jp,j'p'}&=\delta_{jj'}\,S_{pp'}+a^2\left(C^{(2)}_{jj'}-\delta_{jj'}\right)[M_F]_{pp'},\notag
\end{align}
with $\Lambda_j=j(j+1)-s(s+1)$, $C^{(1)}_{jj'}$ from Eq.~\eqref{eq:alpha-beta},
and $C^{(2)}_{jj'}$ from Eq.~\eqref{eq:C2} (Appendix~\ref{app:angular}).
The radial matrices $S_{pp'}$, $T_{pp'}$, and $[M_U]_{pp'}$ for $U=F$, $f_0$,
$f_1$ are the integrals~\eqref{eq:radial-matrices} with the orthogonalized
functions $\tilde\phi_p$ in place of~$\phi_p$; they are given below.
All matrices are complex symmetric.

\paragraph{Radial functions}
The functions $F$, $f_0$, $f_1$ are given in Eqs.~\eqref{eq:F}--\eqref{eq:f1}.
With $\Delta'=2(r-M)$ and $P'=2r$, the function $W$ in~$f_0$ is
\begin{align}
W=\frac{\Delta}{2P}\,\frac{\rmd h}{\rmd r}+\frac{h^2}{4},\qquad
\frac{\rmd h}{\rmd r}=\frac{2\Delta+2r\Delta'}{P^2}-\frac{4r\Delta P'}{P^3}
+\frac{2s}{P}-\frac{2s(r-M)P'}{P^2},
\end{align}
so that all three functions are rational in~$r$ and can be evaluated directly
at a complex radius.

\paragraph{Gaussian integrals}
The Gaussians $\phi_\mu(u)=\exp[-\nu_\mu(u-d_\mu)^2]$, $\mu=1$, \dots,
$\vsub{N}{g}$, are those of Eq.~\eqref{eq:basis} ($\vsub{N}{g}=160$ for
Eq.~\eqref{eq:default-basis}).
With $\bar\nu_{\mu\mu'}\equiv\nu_\mu\nu_{\mu'}/(\nu_\mu+\nu_{\mu'})$, their
overlap and derivative overlap on the real line are
\begin{align}
S^{(0)}_{\mu\mu'}&=\int_{-\infty}^{\infty}\rmd u\;\phi_\mu(u)\,\phi_{\mu'}(u)
=\sqrt{\frac{\pi}{\nu_\mu+\nu_{\mu'}}}\,
\exp\left[-\bar\nu_{\mu\mu'}\left(d_\mu-d_{\mu'}\right)^2\right],\label{eq:S0}\\
T^{(0)}_{\mu\mu'}&=\int_{-\infty}^{\infty}\rmd u\;\frac{\rmd\phi_\mu}{\rmd u}\,\frac{\rmd\phi_{\mu'}}{\rmd u}
=2\bar\nu_{\mu\mu'}
\left[1-2\bar\nu_{\mu\mu'}\left(d_\mu-d_{\mu'}\right)^2\right]S^{(0)}_{\mu\mu'},\label{eq:T0}
\end{align}
where the branch of the square root with positive real part is taken.
The Hermitian Gram matrix $G_{\mu\mu'}=\int\rmd u\,\phi_\mu^*\phi_{\mu'}$ is
given by Eq.~\eqref{eq:S0} with $\nu_\mu$ replaced by $\nu_\mu^*$.

\paragraph{Orthogonalized radial functions}
We diagonalize the normalized Gram matrix
$\hat G_{\mu\mu'}=G_{\mu\mu'}/(G_{\mu\mu}G_{\mu'\mu'})^{1/2}$,
$\sum_{\mu'}\hat G_{\mu\mu'}(\zeta_p)_{\mu'}=\gamma_p(\zeta_p)_\mu$,
keep the $\vsub{N}{r}$ eigenvectors with $\gamma_p>\varepsilon\max_{p'}\gamma_{p'}$,
and define
\begin{align}
\tilde\phi_p(u)=\sum_\mu X_{\mu p}\,\phi_\mu(u),\qquad
X_{\mu p}=\frac{(\zeta_p)_\mu}{\sqrt{G_{\mu\mu}\,\gamma_p}} .
\label{eq:X}
\end{align}
For Eq.~\eqref{eq:default-basis} and $\varepsilon=10^{-10}$, $\vsub{N}{r}=119$.
The selection uses only the real parameter line and does not depend
on~$\theta$, $a$, or the channel.
Since the matrices are bilinear in the basis functions (without complex
conjugation), a matrix $Q_{\mu\mu'}$ between Gaussians becomes
$\sum_{\mu,\mu'}X_{\mu p}Q_{\mu\mu'}X_{\mu'p'}$ between the orthogonalized
functions.

\paragraph{Overlap and kinetic matrices}
For the uniform scaling, $q=\rme^{\rmi\theta}$ is constant, and the integrals
of Eq.~\eqref{eq:radial-matrices} are those on the real line times a phase,
\begin{align}
S_{pp'}=\rme^{\rmi\theta}\sum_{\mu,\mu'}X_{\mu p}\,S^{(0)}_{\mu\mu'}\,X_{\mu'p'},\qquad
T_{pp'}=-\rme^{-\rmi\theta}\sum_{\mu,\mu'}X_{\mu p}\,T^{(0)}_{\mu\mu'}\,X_{\mu'p'} .
\end{align}

\paragraph{Potential matrices}
For $U=F$, $f_0$, $f_1$, Eq.~\eqref{eq:radial-matrices} gives
\begin{align}
[M_U]_{pp'}=\rme^{\rmi\theta}\sum_{\mu,\mu'}X_{\mu p}\,V^{U}_{\mu\mu'}\,X_{\mu'p'},\qquad
V^{U}_{\mu\mu'}=\int_{-\infty}^{\infty}\rmd u\;\phi_\mu(u)\,\phi_{\mu'}(u)\,
U\bigl(r(\rme^{\rmi\theta}u)\bigr).
\label{eq:MU}
\end{align}
The quantity $V^{U}_{\mu\mu'}$ is an integral over the real parameter $u$ of
two Gaussians and the potential evaluated at the point $z=\rme^{\rmi\theta}u$
of the rotated contour, where the radius $r(z)$ is complex.
It has no closed form and is evaluated by quadrature,
\begin{align}
V^{U}_{\mu\mu'}\simeq\sum_\tau w_\tau\,\phi_\mu(u_\tau)\,\phi_{\mu'}(u_\tau)\,U(r_\tau),\qquad
r_\tau=r(\rme^{\rmi\theta}u_\tau),
\label{eq:MU-quadrature}
\end{align}
with the nodes $u_\tau$ and weights $w_\tau$ of a composite eight-point
Gauss--Legendre rule on $[\min_\mu(d_\mu-5b_\mu),\,\max_\mu(d_\mu+5b_\mu)]$
($|u|\le280M$ for Eq.~\eqref{eq:default-basis}), with panels of width at most
$\vsub{b}{min}/2$ and a panel boundary at $u=0$, where $b_\mu$ is the range of
the Gaussian $\mu$.
The radii $r_\tau$ are obtained by the continuation of the inverse tortoise map
described in Appendix~\ref{app:tortoise}, starting from $r(0)=r_0$ and
proceeding separately toward $u>0$ and $u<0$.
The matrix $M_{MF/r}$ of the model perturbation of
Sect.~\ref{sec:nonseparable} is computed in the same way with $U=MF/r$.

\paragraph{Linearization}
The finite eigenvalues of Eq.~\eqref{eq:qep} are obtained from the
$2D\times2D$ pencil~\eqref{eq:linearization}, in which the matrices enter
only through the blocks $-A_0$, $-A_1$, and $A_2$.
The pole normalization of Sect.~\ref{sec:residue} is
$N_n=c_n^{T}(A_1+2\omega_nA_2)c_n$ with the same matrices.

\bibliographystyle{utphys}
\bibliography{ref,ref_ewkb,ref_qnm,ref_res,ref_scattering,ref_dS}

\providecommand{\href}[2]{#2}\begingroup\raggedright\begin{thebibliography}{10}

\bibitem{Kerr:1963ud}
R.~P. Kerr, ``{Gravitational field of a spinning mass as an example of algebraically special metrics},'' \href{http://dx.doi.org/10.1103/PhysRevLett.11.237}{{\em Phys. Rev. Lett.} {\bfseries 11} (1963) 237--238}.

\bibitem{Teukolsky:1972my}
S.~A. Teukolsky, ``{Rotating black holes - separable wave equations for gravitational and electromagnetic perturbations},'' \href{http://dx.doi.org/10.1103/PhysRevLett.29.1114}{{\em Phys. Rev. Lett.} {\bfseries 29} (1972) 1114--1118}.

\bibitem{Teukolsky:1973ha}
S.~A. Teukolsky, ``{Perturbations of a rotating black hole. I. Fundamental equations for gravitational, electromagnetic, and neutrino-field perturbations},'' \href{http://dx.doi.org/10.1086/152444}{{\em Astrophys. J.} {\bfseries 185} (1973) 635--647}.

\bibitem{Kokkotas:1999bd}
K.~D. Kokkotas and B.~G. Schmidt, ``{Quasinormal modes of stars and black holes},'' \href{http://dx.doi.org/10.12942/lrr-1999-2}{{\em Living Rev. Rel.} {\bfseries 2} (1999) 2}, \href{http://arxiv.org/abs/gr-qc/9909058}{{\ttfamily arXiv:gr-qc/9909058}}.

\bibitem{Berti:2009kk}
E.~Berti, V.~Cardoso, and A.~O. Starinets, ``{Quasinormal modes of black holes and black branes},'' \href{http://dx.doi.org/10.1088/0264-9381/26/16/163001}{{\em Class. Quant. Grav.} {\bfseries 26} (2009) 163001}, \href{http://arxiv.org/abs/0905.2975}{{\ttfamily arXiv:0905.2975 [gr-qc]}}.

\bibitem{Konoplya:2011qq}
R.~A. Konoplya and A.~Zhidenko, ``{Quasinormal modes of black holes: From astrophysics to string theory},'' \href{http://dx.doi.org/10.1103/RevModPhys.83.793}{{\em Rev. Mod. Phys.} {\bfseries 83} (2011) 793--836}, \href{http://arxiv.org/abs/1102.4014}{{\ttfamily arXiv:1102.4014 [gr-qc]}}.

\bibitem{LIGOScientific:2016aoc}
{\bfseries LIGO Scientific, Virgo}, B.~P. Abbott {\em et~al.}, ``{Observation of Gravitational Waves from a Binary Black Hole Merger},'' \href{http://dx.doi.org/10.1103/PhysRevLett.116.061102}{{\em Phys. Rev. Lett.} {\bfseries 116} no.~6, (2016) 061102}, \href{http://arxiv.org/abs/1602.03837}{{\ttfamily arXiv:1602.03837 [gr-qc]}}.

\bibitem{Dreyer:2003bv}
O.~Dreyer, B.~J. Kelly, B.~Krishnan, L.~S. Finn, D.~Garrison, and R.~Lopez-Aleman, ``{Black hole spectroscopy: Testing general relativity through gravitational wave observations},'' \href{http://dx.doi.org/10.1088/0264-9381/21/4/003}{{\em Class. Quant. Grav.} {\bfseries 21} (2004) 787--804}, \href{http://arxiv.org/abs/gr-qc/0309007}{{\ttfamily arXiv:gr-qc/0309007}}.

\bibitem{Berti:2005ys}
E.~Berti, V.~Cardoso, and C.~M. Will, ``{On gravitational-wave spectroscopy of massive black holes with the space interferometer LISA},'' \href{http://dx.doi.org/10.1103/PhysRevD.73.064030}{{\em Phys. Rev. D} {\bfseries 73} (2006) 064030}, \href{http://arxiv.org/abs/gr-qc/0512160}{{\ttfamily arXiv:gr-qc/0512160}}.

\bibitem{Berti:2025hly}
E.~Berti {\em et~al.}, ``{Black hole spectroscopy: from theory to experiment},'' \href{http://dx.doi.org/10.1088/1361-6382/ae59e2}{{\em Class. Quant. Grav.} {\bfseries 43} no.~12, (2026) 123001}, \href{http://arxiv.org/abs/2505.23895}{{\ttfamily arXiv:2505.23895 [gr-qc]}}.

\bibitem{Leaver:1985ax}
E.~W. Leaver, ``{An Analytic representation for the quasi normal modes of Kerr black holes},'' \href{http://dx.doi.org/10.1098/rspa.1985.0119}{{\em Proc. Roy. Soc. Lond. A} {\bfseries 402} (1985) 285--298}.

\bibitem{Nollert:1993zz}
H.-P. Nollert, ``{Quasinormal modes of Schwarzschild black holes: The determination of quasinormal frequencies with very large imaginary parts},'' \href{http://dx.doi.org/10.1103/PhysRevD.47.5253}{{\em Phys. Rev. D} {\bfseries 47} (1993) 5253--5258}.

\bibitem{Cook:2014cta}
G.~B. Cook and M.~Zalutskiy, ``{Gravitational perturbations of the Kerr geometry: High-accuracy study},'' \href{http://dx.doi.org/10.1103/PhysRevD.90.124021}{{\em Phys. Rev. D} {\bfseries 90} no.~12, (2014) 124021}, \href{http://arxiv.org/abs/1410.7698}{{\ttfamily arXiv:1410.7698 [gr-qc]}}.

\bibitem{Stein:2019mop}
L.~C. Stein, ``{qnm: A Python package for calculating Kerr quasinormal modes, separation constants, and spherical-spheroidal mixing coefficients},'' \href{http://dx.doi.org/10.21105/joss.01683}{{\em J. Open Source Softw.} {\bfseries 4} no.~42, (2019) 1683}, \href{http://arxiv.org/abs/1908.10377}{{\ttfamily arXiv:1908.10377 [gr-qc]}}.

\bibitem{Glampedakis:2003dn}
K.~Glampedakis and N.~Andersson, ``{Quick and dirty methods for studying black-hole resonances},'' \href{http://dx.doi.org/10.1088/0264-9381/20/15/312}{{\em Class. Quant. Grav.} {\bfseries 20} (2003) 3441--3464}, \href{http://arxiv.org/abs/gr-qc/0304030}{{\ttfamily arXiv:gr-qc/0304030}}.

\bibitem{Motohashi:2024fwt}
H.~Motohashi, ``{Resonant Excitation of Quasinormal Modes of Black Holes},'' \href{http://dx.doi.org/10.1103/PhysRevLett.134.141401}{{\em Phys. Rev. Lett.} {\bfseries 134} no.~14, (2025) 141401}, \href{http://arxiv.org/abs/2407.15191}{{\ttfamily arXiv:2407.15191 [gr-qc]}}.

\bibitem{Motohashi:2024zenodo}
H.~Motohashi, ``{Kerr quasinormal mode frequencies and excitation factors}.'' Zenodo (v0.2.0), 2025.
\newblock \url{https://doi.org/10.5281/zenodo.14380191}.

\bibitem{Zhang:2013ksa}
Z.~Zhang, E.~Berti, and V.~Cardoso, ``{Quasinormal ringing of Kerr black holes. II. Excitation by particles falling radially with arbitrary energy},'' \href{http://dx.doi.org/10.1103/PhysRevD.88.044018}{{\em Phys. Rev. D} {\bfseries 88} (2013) 044018}, \href{http://arxiv.org/abs/1305.4306}{{\ttfamily arXiv:1305.4306 [gr-qc]}}.

\bibitem{Lo:2025njp}
R.~K.~L. Lo, L.~Sabani, and V.~Cardoso, ``{Quasinormal modes and excitation factors of Kerr black holes},'' \href{http://dx.doi.org/10.1103/PhysRevD.111.124002}{{\em Phys. Rev. D} {\bfseries 111} no.~12, (2025) 124002}, \href{http://arxiv.org/abs/2504.00084}{{\ttfamily arXiv:2504.00084 [gr-qc]}}.

\bibitem{Kubota:2025hjk}
K.-i. Kubota and H.~Motohashi, ``{Resonance in black hole ringdown: Benchmarking quasinormal mode excitation and extraction},'' \href{http://dx.doi.org/10.1103/pwyd-nv6v}{{\em Phys. Rev. D} {\bfseries 113} no.~4, (2026) 043053}, \href{http://arxiv.org/abs/2509.06411}{{\ttfamily arXiv:2509.06411 [gr-qc]}}.

\bibitem{Ansorg:2016ztf}
M.~Ansorg and R.~Panosso~Macedo, ``{Spectral decomposition of black-hole perturbations on hyperboloidal slices},'' \href{http://dx.doi.org/10.1103/PhysRevD.93.124016}{{\em Phys. Rev. D} {\bfseries 93} no.~12, (2016) 124016}, \href{http://arxiv.org/abs/1604.02261}{{\ttfamily arXiv:1604.02261 [gr-qc]}}.

\bibitem{PanossoMacedo:2019npm}
R.~Panosso~Macedo, ``{Hyperboloidal framework for the Kerr spacetime},'' {\em Class. Quant. Grav.} {\bfseries 37} no.~6, (2020) 065019, \href{http://arxiv.org/abs/1910.13452}{{\ttfamily arXiv:1910.13452 [gr-qc]}}.

\bibitem{Ripley:2022ypi}
J.~L. Ripley, ``{Computing the quasinormal modes and eigenfunctions for the Teukolsky equation using horizon penetrating, hyperboloidally compactified coordinates},'' {\em Class. Quant. Grav.} {\bfseries 39} no.~14, (2022) 145009, \href{http://arxiv.org/abs/2202.03837}{{\ttfamily arXiv:2202.03837 [gr-qc]}}.

\bibitem{PanossoMacedo:2024nkw}
R.~Panosso~Macedo and A.~Zenginoglu, ``{Hyperboloidal approach to quasinormal modes},'' \href{http://dx.doi.org/10.3389/fphy.2024.1497601}{{\em Front. in Phys.} {\bfseries 12} (2024) 1497601}, \href{http://arxiv.org/abs/2409.11478}{{\ttfamily arXiv:2409.11478 [gr-qc]}}.

\bibitem{Assaad:2025nbv}
J.~Assaad and R.~Panosso~Macedo, ``{Quasinormal modes in Kerr spacetime as a 2D eigenvalue problem},'' \href{http://dx.doi.org/10.1088/1361-6382/ae24da}{{\em Class. Quant. Grav.} {\bfseries 42} no.~24, (2025) 245008}, \href{http://arxiv.org/abs/2506.04326}{{\ttfamily arXiv:2506.04326 [gr-qc]}}.

\bibitem{London:2026npk}
L.~London and M.~Foucoin, ``{Natural polynomials for Kerr quasinormal modes},'' {\em Phys. Rev. D} {\bfseries 113} (2026) 044009, \href{http://arxiv.org/abs/2312.17680}{{\ttfamily arXiv:2312.17680 [gr-qc]}}.

\bibitem{London:2026rsp}
L.~T. London, ``{Radial scalar product for Kerr quasinormal modes},'' \href{http://dx.doi.org/10.1103/vy3q-nx3w}{{\em Phys. Rev. D} {\bfseries 113} (2026) 044008}, \href{http://arxiv.org/abs/2312.17678}{{\ttfamily arXiv:2312.17678 [gr-qc]}}.

\bibitem{Dias:2015wqa}
{\'O}.~J.~C. Dias, M.~Godazgar, and J.~E. Santos, ``{Linear Mode Stability of the Kerr-Newman Black Hole and Its Quasinormal Modes},'' \href{http://dx.doi.org/10.1103/PhysRevLett.114.151101}{{\em Phys. Rev. Lett.} {\bfseries 114} no.~15, (2015) 151101}, \href{http://arxiv.org/abs/1501.04625}{{\ttfamily arXiv:1501.04625 [gr-qc]}}.

\bibitem{Chung:2023zdq}
A.~K.-W. Chung, P.~Wagle, and N.~Yunes, ``{Spectral method for the gravitational perturbations of black holes: Schwarzschild background case},'' \href{http://dx.doi.org/10.1103/PhysRevD.107.124032}{{\em Phys. Rev. D} {\bfseries 107} no.~12, (2023) 124032}, \href{http://arxiv.org/abs/2302.11624}{{\ttfamily arXiv:2302.11624 [gr-qc]}}.

\bibitem{Chung:2023wkd}
A.~K.-W. Chung, P.~Wagle, and N.~Yunes, ``{Spectral method for metric perturbations of black holes: Kerr background case in general relativity},'' \href{http://dx.doi.org/10.1103/PhysRevD.109.044072}{{\em Phys. Rev. D} {\bfseries 109} no.~4, (2024) 044072}, \href{http://arxiv.org/abs/2312.08435}{{\ttfamily arXiv:2312.08435 [gr-qc]}}.

\bibitem{Blazquez-Salcedo:2023hwg}
J.~L. Bl{\'a}zquez-Salcedo, F.~S. Khoo, J.~Kunz, and L.~M. Gonz{\'a}lez-Romero, ``{Quasinormal modes of Kerr black holes using a spectral decomposition of the metric perturbations},'' \href{http://arxiv.org/abs/2312.10754}{{\ttfamily arXiv:2312.10754 [gr-qc]}}.

\bibitem{Ghosh:2023etd}
R.~Ghosh, N.~Franchini, S.~H. V{\"o}lkel, and E.~Barausse, ``{Quasinormal modes of nonseparable perturbation equations: The scalar non-Kerr case},'' \href{http://dx.doi.org/10.1103/PhysRevD.108.024038}{{\em Phys. Rev. D} {\bfseries 108} (2023) 024038}, \href{http://arxiv.org/abs/2303.00088}{{\ttfamily arXiv:2303.00088 [gr-qc]}}.

\bibitem{Pombo:2025urp}
A.~M. Pombo and L.~Pizzuti, ``{Teukolsky by design: A hybrid spectral-PINN solver for Kerr quasinormal modes},'' \href{http://dx.doi.org/10.1088/1475-7516/2026/03/009}{{\em JCAP} {\bfseries 03} (2026) 009}, \href{http://arxiv.org/abs/2511.15796}{{\ttfamily arXiv:2511.15796 [gr-qc]}}.

\bibitem{Ferrer-Sanchez:2026kqn}
A.~Ferrer-S{\'a}nchez, D.~D. Doneva, J.~D. Mart{\'\i}n-Guerrero, S.~S. Yazadjiev, R.~Ruiz~de Austri-Bazan, Y.~Vives-Gilabert, and J.~A. Font, ``{Kerr Quasinormal Modes without Variable Separation: A Two-Dimensional Hyperboloidal Teukolsky Solver with Physics-Informed Neural Networks},'' \href{http://arxiv.org/abs/2608.19774}{{\ttfamily arXiv:2608.19774 [gr-qc]}}.

\bibitem{Aguilar:1971ve}
J.~Aguilar and J.~M. Combes, ``{A class of analytic perturbations for one-body schroedinger hamiltonians},'' \href{http://dx.doi.org/10.1007/BF01877510}{{\em Commun. Math. Phys.} {\bfseries 22} (1971) 269--279}.

\bibitem{Balslev:1971vb}
E.~Balslev and J.~M. Combes, ``{Spectral properties of many-body schroedinger operators with dilatation-analytic interactions},'' \href{http://dx.doi.org/10.1007/BF01877511}{{\em Commun. Math. Phys.} {\bfseries 22} (1971) 280--294}.

\bibitem{Simon1972BalslevCombes}
B.~Simon, ``Quadratic form techniques and the {Balslev-Combes} theorem,'' \href{http://dx.doi.org/10.1007/BF01649654}{{\em Commun. Math. Phys.} {\bfseries 27} no.~1, (1972) 1--9}.

\bibitem{Moiseyev:1998gjp}
N.~Moiseyev, ``{Quantum theory of resonances: calculating energies, widths and cross-sections by complex scaling},'' \href{http://dx.doi.org/10.1016/S0370-1573(98)00002-7}{{\em Phys. Rept.} {\bfseries 302} no.~5-6, (1998) 212--293}.

\bibitem{Moiseyev:2011}
N.~Moiseyev, {\em {Non-Hermitian Quantum Mechanics}}.
\newblock Cambridge University Press, Cambridge, 2011.

\bibitem{Myo:2014ypa}
T.~Myo, Y.~Kikuchi, H.~Masui, and K.~Kat{\={o}}, ``{Recent development of complex scaling method for many-body resonances and continua in light nuclei},'' \href{http://dx.doi.org/10.1016/j.ppnp.2014.08.001}{{\em Prog. Part. Nucl. Phys.} {\bfseries 79} (2014) 1--56}, \href{http://arxiv.org/abs/1410.4356}{{\ttfamily arXiv:1410.4356 [nucl-th]}}.

\bibitem{Hiyama:2003cu}
E.~Hiyama, Y.~Kino, and M.~Kamimura, ``{Gaussian expansion method for few-body systems},'' \href{http://dx.doi.org/10.1016/S0146-6410(03)90015-9}{{\em Prog. Part. Nucl. Phys.} {\bfseries 51} (2003) 223--307}.

\bibitem{Stucker:2024bgz}
T.~Stucker, ``{Quasinormal modes for the Kerr black hole},'' \href{http://arxiv.org/abs/2407.04612}{{\ttfamily arXiv:2407.04612 [math.AP]}}.

\bibitem{Gajic:2024xrn}
D.~Gajic and C.~M. Warnick, ``{Quasinormal modes on Kerr spacetimes},'' \href{http://dx.doi.org/10.1016/j.jfa.2026.111742}{{\em J. Funct. Anal.} (2026) 111742}, \href{http://arxiv.org/abs/2407.04098}{{\ttfamily arXiv:2407.04098 [gr-qc]}}.

\bibitem{Ogawa:2026veu}
S.~Ogawa, T.~Hirose, and O.~Morikawa, ``{Complex scaling approach to quasinormal modes of Schwarzschild and Reissner--Nordstr{\"o}m black holes},'' \href{http://dx.doi.org/10.1093/ptep/ptag160}{{\em PTEP} {\bfseries 2026} no.~9, (2026) 093E03}, \href{http://arxiv.org/abs/2604.20442}{{\ttfamily arXiv:2604.20442 [hep-th]}}.

\bibitem{Ogawa:2026sds}
S.~Ogawa, O.~Morikawa, and T.~Hirose, ``{Quasinormal modes and continuum response of de Sitter black holes via complex scaling method},'' \href{http://arxiv.org/abs/2605.03277}{{\ttfamily arXiv:2605.03277 [hep-th]}}.

\bibitem{Morikawa:2026rlr}
O.~Morikawa, S.~Ogawa, and T.~Hirose, ``{Riesz--Laurent representation of black-hole scattering and sourced response at exceptional points},'' \href{http://arxiv.org/abs/2608.14752}{{\ttfamily arXiv:2608.14752 [gr-qc]}}.

\bibitem{Morikawa:2026tlr}
O.~Morikawa, ``{Two Languages for the Same Resonance: From Nuclear Decay to Black-Hole Ringdown},'' \href{http://arxiv.org/abs/2608.29806}{{\ttfamily arXiv:2608.29806 [gr-qc]}}.

\bibitem{Hughes:1999bq}
S.~A. Hughes, ``{The evolution of circular, nonequatorial orbits of Kerr black holes due to gravitational wave emission},'' \href{http://dx.doi.org/10.1103/PhysRevD.61.084004}{{\em Phys. Rev. D} {\bfseries 61} (2000) 084004}, \href{http://arxiv.org/abs/gr-qc/9910091}{{\ttfamily arXiv:gr-qc/9910091}}.

\bibitem{Nunez:2010ra}
D.~N{\'u}{\~n}ez, J.~C. Degollado, and C.~Palenzuela, ``{One dimensional description of the gravitational perturbation in a Kerr background},'' \href{http://dx.doi.org/10.1103/PhysRevD.81.064011}{{\em Phys. Rev. D} {\bfseries 81} (2010) 064011}, \href{http://arxiv.org/abs/1002.2227}{{\ttfamily arXiv:1002.2227 [gr-qc]}}.

\bibitem{Dolan:2012yt}
S.~R. Dolan, ``{Superradiant instabilities of rotating black holes in the time domain},'' \href{http://dx.doi.org/10.1103/PhysRevD.87.124026}{{\em Phys. Rev. D} {\bfseries 87} (2013) 124026}, \href{http://arxiv.org/abs/1212.1477}{{\ttfamily arXiv:1212.1477 [gr-qc]}}.

\bibitem{Csukas:2019kcb}
K.~Csuk{\'a}s, I.~R{\'a}cz, and G.~Z. T{\'o}th, ``{Numerical investigation of the dynamics of linear spin $s$ fields on a Kerr background: Late-time tails of spin $s=\pm1,\pm2$ fields},'' \href{http://dx.doi.org/10.1103/PhysRevD.100.104025}{{\em Phys. Rev. D} {\bfseries 100} (2019) 104025}, \href{http://arxiv.org/abs/1905.09082}{{\ttfamily arXiv:1905.09082 [gr-qc]}}.

\bibitem{Tisseur:2001}
F.~Tisseur and K.~Meerbergen, ``{The quadratic eigenvalue problem},'' \href{http://dx.doi.org/10.1137/S0036144500381988}{{\em SIAM Rev.} {\bfseries 43} (2001) 235--286}.

\bibitem{Li:2022pcy}
D.~Li, P.~Wagle, Y.~Chen, and N.~Yunes, ``{Perturbations of Spinning Black Holes beyond General Relativity: Modified Teukolsky Equation},'' \href{http://dx.doi.org/10.1103/PhysRevX.13.021029}{{\em Phys. Rev. X} {\bfseries 13} (2023) 021029}, \href{http://arxiv.org/abs/2206.10652}{{\ttfamily arXiv:2206.10652 [gr-qc]}}.

\bibitem{Hussain:2022ins}
A.~Hussain and A.~Zimmerman, ``{Approach to computing spectral shifts for black holes beyond Kerr},'' \href{http://dx.doi.org/10.1103/PhysRevD.106.104018}{{\em Phys. Rev. D} {\bfseries 106} no.~10, (2022) 104018}, \href{http://arxiv.org/abs/2206.10653}{{\ttfamily arXiv:2206.10653 [gr-qc]}}.

\bibitem{Cano:2023tmv}
P.~A. Cano, K.~Fransen, T.~Hertog, and S.~Maenaut, ``{Universal Teukolsky equations and black hole perturbations in higher-derivative gravity},'' \href{http://dx.doi.org/10.1103/PhysRevD.108.024040}{{\em Phys. Rev. D} {\bfseries 108} (2023) 024040}, \href{http://arxiv.org/abs/2304.02663}{{\ttfamily arXiv:2304.02663 [gr-qc]}}.

\bibitem{Leaver:1986gd}
E.~W. Leaver, ``{Spectral decomposition of the perturbation response of the Schwarzschild geometry},'' \href{http://dx.doi.org/10.1103/PhysRevD.34.384}{{\em Phys. Rev. D} {\bfseries 34} (1986) 384--408}.

\bibitem{Zimmerman:2014aha}
A.~Zimmerman, H.~Yang, Z.~Mark, Y.~Chen, and L.~Lehner, ``{Quasinormal Modes Beyond Kerr},'' \href{http://dx.doi.org/10.1007/978-3-319-10488-1_19}{{\em Astrophys. Space Sci. Proc.} {\bfseries 40} (2015) 217--223}, \href{http://arxiv.org/abs/1406.4206}{{\ttfamily arXiv:1406.4206 [gr-qc]}}.

\bibitem{Green:2022htq}
S.~R. Green, S.~Hollands, L.~Sberna, V.~Toomani, and P.~Zimmerman, ``{Conserved currents for a Kerr black hole and orthogonality of quasinormal modes},'' \href{http://dx.doi.org/10.1103/PhysRevD.107.064030}{{\em Phys. Rev. D} {\bfseries 107} (2023) 064030}, \href{http://arxiv.org/abs/2210.15935}{{\ttfamily arXiv:2210.15935 [gr-qc]}}.

\bibitem{Berti:2006wq}
E.~Berti and V.~Cardoso, ``{Quasinormal ringing of Kerr black holes. I. The excitation factors},'' \href{http://dx.doi.org/10.1103/PhysRevD.74.104020}{{\em Phys. Rev. D} {\bfseries 74} (2006) 104020}, \href{http://arxiv.org/abs/gr-qc/0605118}{{\ttfamily arXiv:gr-qc/0605118}}.

\bibitem{Oshita:2021iyn}
N.~Oshita, ``{Ease of excitation of black hole ringing: Quantifying the importance of overtones by the excitation factors},'' \href{http://dx.doi.org/10.1103/PhysRevD.104.124032}{{\em Phys. Rev. D} {\bfseries 104} (2021) 124032}, \href{http://arxiv.org/abs/2109.09757}{{\ttfamily arXiv:2109.09757 [gr-qc]}}.

\bibitem{Mark:2014aja}
Z.~Mark, H.~Yang, A.~Zimmerman, and Y.~Chen, ``{Quasinormal modes of weakly charged Kerr-Newman spacetimes},'' \href{http://dx.doi.org/10.1103/PhysRevD.91.044025}{{\em Phys. Rev. D} {\bfseries 91} (2015) 044025}, \href{http://arxiv.org/abs/1409.5800}{{\ttfamily arXiv:1409.5800 [gr-qc]}}.

\bibitem{Lestingi:2026spt}
J.~Lestingi, L.~Sberna, and S.~R. Green, ``{Schr{\"o}dinger perturbation theory for black hole quasinormal modes},'' \href{http://arxiv.org/abs/2607.19492}{{\ttfamily arXiv:2607.19492 [gr-qc]}}.

\bibitem{Boyer:1966qh}
R.~H. Boyer and R.~W. Lindquist, ``{Maximal analytic extension of the Kerr metric},'' \href{http://dx.doi.org/10.1063/1.1705193}{{\em J. Math. Phys.} {\bfseries 8} (1967) 265}.

\bibitem{Newman:1966ub}
E.~T. Newman and R.~Penrose, ``{Note on the Bondi-Metzner-Sachs group},'' \href{http://dx.doi.org/10.1063/1.1931221}{{\em J. Math. Phys.} {\bfseries 7} (1966) 863--870}.

\bibitem{Goldberg:1966uu}
J.~N. Goldberg, A.~J. MacFarlane, E.~T. Newman, F.~Rohrlich, and E.~C.~G. Sudarshan, ``{Spin-$s$ spherical harmonics and $\eth$},'' \href{http://dx.doi.org/10.1063/1.1705135}{{\em J. Math. Phys.} {\bfseries 8} (1967) 2155}.

\bibitem{Bardeen:1973xb}
J.~M. Bardeen and W.~H. Press, ``{Radiation fields in the Schwarzschild background},'' {\em J. Math. Phys.} {\bfseries 14} (1973) 7--19.

\bibitem{Simon1979ECS}
B.~Simon, ``The definition of molecular resonance curves by the method of exterior complex scaling,'' \href{http://dx.doi.org/10.1016/0375-9601(79)90165-8}{{\em Phys. Lett. A} {\bfseries 71} (1979) 211--214}.

\bibitem{Ohtsubo:2013}
S.-I. Ohtsubo, Y.~Fukushima, M.~Kamimura, and E.~Hiyama, ``{Complex-scaling calculation of three-body resonances using complex-range Gaussian basis functions: Application to $3\alpha$ resonances in $^{12}$C},'' \href{http://dx.doi.org/10.1093/ptep/ptt048}{{\em PTEP} {\bfseries 2013} (2013) 073D02}, \href{http://arxiv.org/abs/1302.4256}{{\ttfamily arXiv:1302.4256 [nucl-th]}}.

\bibitem{Moler:1973}
C.~B. Moler and G.~W. Stewart, ``{An algorithm for generalized matrix eigenvalue problems},'' \href{http://dx.doi.org/10.1137/0710024}{{\em SIAM J. Numer. Anal.} {\bfseries 10} (1973) 241--256}.

\bibitem{Bezanson:2017}
J.~Bezanson, A.~Edelman, S.~Karpinski, and V.~B. Shah, ``{Julia: A fresh approach to numerical computing},'' \href{http://dx.doi.org/10.1137/141000671}{{\em SIAM Rev.} {\bfseries 59} (2017) 65--98}, \href{http://arxiv.org/abs/1411.1607}{{\ttfamily arXiv:1411.1607 [cs.MS]}}.

\bibitem{Teukolsky:1974yv}
S.~A. Teukolsky and W.~H. Press, ``{Perturbations of a rotating black hole. III. Interaction of the hole with gravitational and electromagnetic radiation},'' \href{http://dx.doi.org/10.1086/153180}{{\em Astrophys. J.} {\bfseries 193} (1974) 443--461}.

\bibitem{Detweiler:1980gk}
S.~L. Detweiler, ``{Black holes and gravitational waves. III. The resonant frequencies of rotating holes},'' \href{http://dx.doi.org/10.1086/158109}{{\em Astrophys. J.} {\bfseries 239} (1980) 292--295}.

\bibitem{Hod:2008zz}
S.~Hod, ``{Slow relaxation of rapidly rotating black holes},'' \href{http://dx.doi.org/10.1103/PhysRevD.78.084035}{{\em Phys. Rev. D} {\bfseries 78} (2008) 084035}, \href{http://arxiv.org/abs/0811.3806}{{\ttfamily arXiv:0811.3806 [gr-qc]}}.

\bibitem{Yang:2012pj}
H.~Yang, F.~Zhang, A.~Zimmerman, D.~A. Nichols, E.~Berti, and Y.~Chen, ``{Branching of quasinormal modes for nearly extremal Kerr black holes},'' \href{http://dx.doi.org/10.1103/PhysRevD.87.041502}{{\em Phys. Rev. D} {\bfseries 87} no.~4, (2013) 041502}, \href{http://arxiv.org/abs/1212.3271}{{\ttfamily arXiv:1212.3271 [gr-qc]}}.

\bibitem{Yang:2013uba}
H.~Yang, A.~Zimmerman, A.~Zengino{\u{g}}lu, F.~Zhang, E.~Berti, and Y.~Chen, ``{Quasinormal modes of nearly extremal Kerr spacetimes: spectrum bifurcation and power-law ringdown},'' \href{http://dx.doi.org/10.1103/PhysRevD.88.044047}{{\em Phys. Rev. D} {\bfseries 88} no.~4, (2013) 044047}, \href{http://arxiv.org/abs/1307.8086}{{\ttfamily arXiv:1307.8086 [gr-qc]}}.

\bibitem{Hintz:2026jiw}
P.~Hintz, ``{Perturbations of Kerr--Newman black holes: separation and mode stability},'' \href{http://arxiv.org/abs/2609.33661}{{\ttfamily arXiv:2609.33661 [gr-qc]}}.

\bibitem{Destounis:2026ljd}
K.~Destounis, V.~Cardoso, and P.~Hintz, ``{The quasinormal modes of Kerr--Newman black holes: a separated approach},'' \href{http://arxiv.org/abs/2610.07142}{{\ttfamily arXiv:2610.07142 [gr-qc]}}.

\bibitem{Sarkar:2026xkq}
S.~Sarkar, S.~Gera, A.~Chowdhury, C.~Singha, S.~Mundakkal~Dasan, and S.~Chakraborty, ``{Quasinormal modes of Kerr--Newman--de Sitter black holes: Linear stability and strong cosmic censorship conjecture},'' \href{http://arxiv.org/abs/2611.09606}{{\ttfamily arXiv:2611.09606 [gr-qc]}}.

\end{thebibliography}\endgroup
\end{document}